\pdfoutput=1
\documentclass[twocolumn]{aastex631}

\usepackage[T1]{fontenc}
\let\AASsavediftighten\iftighten
\long\def\iftighten#1\else#2\fi{#2}
\usepackage{microtype}
\let\iftighten\AASsavediftighten
\makeatletter
\newcommand{\needspace}[1]{\par\penalty-100\begingroup
  \ifdim\pagegoal<\maxdimen
    \ifdim\dimexpr\pagegoal-\pagetotal\relax<#1\relax\vfil\break\fi
  \fi\endgroup}
\newcommand{\aq}{\textquotesingle}
\makeatother
\usepackage{amsmath}
\usepackage{amssymb}
\usepackage{array}
\usepackage{booktabs}

\newcommand{\tkub}{\_\allowbreak}
\newcommand{\dotb}{.\allowbreak}

\newcommand{\scb}{;\allowbreak}
\newcommand{\id}[1]{\texttt{#1}}
\shorttitle{Metadata Audit of Gaia DR4}
\shortauthors{Baig}
\hypersetup{pdftitle={Time Origins and Metadata Defects in ESA Gaia DR4 VOParquet and TAP Products},
  pdfauthor={River Tamoor Baig}}

\begin{document}

\title{Time Origins and Metadata Defects in ESA \textit{Gaia} DR4 VOParquet and TAP Products}

\author[0009-0007-9272-9577]{River Tamoor Baig}
\affiliation{Independent Researcher}
\email{hi@rtk.dev}

\begin{abstract}
Applying the embedded VOTable XML time origin in ESA's \textit{Gaia} Data Release 4 (DR4) orbital catalogs shifts periastron 7.5 yr (2,739.375 d) early. Although all 10 orbital VOParquet products declare J2010.0, fixed-element tests on 14 radial-velocity systems, three along-scan astrometric systems, and 34 matched resolved pairs, alongside cross-table phase comparisons, show that periastron is referenced to J2017.5. Using J2010.0 displaces orbital phase beyond 0.10 cycle for 80.44\% of 6,596,994 primary solutions and beyond 0.25 cycle for 50.81\%. A table-wide offset is unsafe, however, because nonzero external dates in constrained radial-velocity rows already hold full Julian Dates, while other products bind intervals or spacecraft-centric times to barycentric time. Auditing representative headers across all 142 public DR4 bulk products and selected Table Access Protocol (TAP) columns uncovers defects in 27 products beyond ESA's Known Issues as of 2026 December 22. These span three malformed XML headers, shared TAP and VOParquet unit errors across over 71 million populated cells, incompatible Unified Content Descriptors, and linear units on logarithmic stellar ages and accretion rates. In Solar System epoch spectra, headers and documentation both specify barycentric times. Measured transit delays across three archive bins support spacecraft reception times instead. I provide column-specific conversion rules, a provenance-checked Python reference implementation that suspends overrides when headers change, and numerical tests that catch errors even when metadata and documentation agree.
\end{abstract}


\section{Introduction}
\label{sec:intro}

A single row for HD~14787 in \textit{Gaia} Data Release 4 (DR4) shows why a pipeline cannot assign one time origin across an entire table (Table~\ref{tab:worked_example}). In that record, the periastron epoch counts days from J2017.5, whereas the external radial-velocity (RV) reference epoch is already a full Julian Date (JD). Because the embedded XML binds both fields to J2010.0, applying it shifts periastron 7.50 yr early and pushes the RV reference nearly 6,722 yr late. Meanwhile, the adjacent uncertainty fields measure intervals and require no epoch conversion.

\begin{table*}[t]
\centering
\caption{Dates and Intervals for HD~14787 in \id{RvConstrainedSingleSystems} (Source \id{24570756281835392})}
\label{tab:worked_example}
\footnotesize
\setlength{\tabcolsep}{5.0pt}
\begin{tabular*}{\textwidth}{@{\extracolsep{\fill}}lrlll@{}}
\toprule
Column & Raw (d) & XML origin & Applying the XML origin & Adopted interpretation \\
\midrule
\id{t\_periastron} & $300.191895$ & J2010.0 & JD $2{,}455{,}497.691895$ & BJD$_{\rm TCB}$ $2{,}458{,}237.066895$ \\
\id{t0\_rv} & $2{,}455{,}555.0$ & J2010.0 & JD $4{,}910{,}752.5$ & Keep full JD \\
\id{t\_periastron\_error\_p} & $26.161346$ & Unbound & Unchanged & Upper error ($+26.16$ d) \\
\id{t\_periastron\_error\_m} & $37.994324$ & Unbound & Unchanged & Lower error ($-37.99$ d) \\
\id{t0\_rv\_error\_p} & $49.0$ & Unbound & Unchanged & Upper error ($+49$ d) \\
\bottomrule
\end{tabular*}\par\smallskip
\begin{minipage}{0.96\textwidth}
\footnotesize
\textit{Note.} For $P=677.30188^{+7.95}_{-7.90}$ d and $e=0.14959$, the origin difference is four periods plus $30.2$ d ($0.045$ cycle). This deterministic shift of the nominal ephemeris is comparable to the period uncertainty alone after four orbits ($\simeq32$ d). A prediction interval also depends on the epoch errors and the covariance between epoch and period.
\end{minipage}
\end{table*}

DR4, released on 2026 December 2 \citep{deBruijne2026,Brown2026,Hernandez2026}, extends the mission and DR3 catalogs \citep{Prusti2016,Vallenari2023} with orbital solutions for non-single stars (NSS) and candidate dormant black holes \citep{Arenou2026,Damerdji2026,Mazeh2026,Sahlmann2026}. The bulk files follow VOParquet 1.0, an International Virtual Observatory Alliance (IVOA) Note published on 2025 January 16 \citep{Taylor2025} that embeds VOTable 1.5 metadata \citep{Ochsenbein2025} inside Parquet files for readers such as TOPCAT \citep{Taylor2005}. Binary Parquet types take precedence in a conflict, and since readers are free to discard the XML, a client that reads only the stored numbers leaves the dates unchanged.

The footer key \id{IVOA\dotb VOTable-Parquet\dotb content} stores coordinate and time systems, physical units \citep{Cecconi2023}, and Unified Content Descriptors (UCDs) \citep{PreiteMartinez2024}. When a client interprets these declarations, malformed XML halts parsing, whereas valid but erroneous metadata alters a physical quantity without raising an error. That second failure mode also affects Table Access Protocol (TAP) users whenever the database and bulk export share the same unit error.

I compare headers across all 142 public DR4 bulk products against selected ESA TAP responses, the DR4 Data Model \citep[hereafter DM, chap.~25]{GaiaDR4Docs2026}, and numerical evidence from the observations. Throughout, I distinguish direct measurements, relative ties between tables, checks against documented ranges, and schema-only extensions. Sections~\ref{sec:orbital}--\ref{sec:timesys_other} detail the defects, and Section~\ref{sec:workarounds} presents conversion rules and export checks.

\section{Archive Coverage and Methods}
\label{sec:methods}

\subsection{Public VOParquet Products}

The \href{https://cdn.gea.esac.esa.int/Gaia/gdr4/}{ESA bulk archive} lists 142 products across 21 top-level directories. I examined one representative file per product, including the $20{,}000$-row \id{GaiaSource} thumbnail. The six additional entries in ESA's 148-table size manifest are epoch products served through DataLink or ESA Datalabs. Their Golden Sample subsets are included in the bulk survey.

The 142 products have 141 distinct XML table names. \id{GaiaSource} and \id{GaiaSourceWithRv} share the name \id{gaia\_source} and an identical XML header. The six Golden Samples omit that suffix in XML. I therefore key each rule by release, authoritative product or TAP table, and exact column.

I extracted the XML from Parquet footers via HTTP range requests. Four full orbital shards matched ESA's MD5 checksums. Second shards from a different sky region had identical XML in both \id{NssTwoBodyOrbit} and \id{ApEmission} (1,788 shards each). Extrapolating to complete products assumes uniform headers in the remaining shards. I parsed the XML with Python's \id{ElementTree} and Astropy 8.0.3 in warning mode, then tested each distinct unit with Astropy's standalone strict VOUnit parser (\id{astropy\dotb units\dotb Unit(..., format=\aq vounit\aq, parse\tkub strict=\aq raise\aq)}).

\subsection{TAP Comparisons and Structural Invariants}

On 2026 December 22 I queried \id{tap\tkub schema\dotb columns} at \href{https://gea.esac.esa.int/tap-server/tap}{ESA TAP} for 35 selected columns in nine tables. I supplemented these data with two earlier \id{GbotObservation} columns and targeted follow-up queries. Five cases were audited from VOParquet XML headers and the DR4 Data Model rather than live TAP: \id{Vari\allowbreak Microlensing}, \id{Mcmc\allowbreak Samples\allowbreak GspPhot}, \id{ApEmission} \id{massaccrrate\tkub espcs*}, \id{ApHot} \id{\{rzeromag,\allowbreak rvmag\}\tkub esphs\tkub uncertainty}, and \id{SsoObservation} \id{g\tkub flux}. TAP exposes units and UCDs but lacks the embedded XML time-system links. The comparison with \href{https://www.cosmos.esa.int/web/gaia/dr4-known-issues}{ESA's DR4 Known Issues} uses the December 22 snapshot of 35 entries published 2026 December 2 (one updated 2026 December 21). I reported the core orbital and header findings to the ESA \textit{Gaia} Helpdesk.

The sweep also recovered two known issues across three products: \id{observation\tkub time} in \id{ApRvsEpoch} and \id{ApXpEpoch} stores On-Board Mission Timeline (OBMT) nanoseconds under a unit of days, while \id{phase\tkub angle} in \id{SsoObservation} stores radians under a degree label. Both are excluded from the new defect count.

The sampled files contain $5{,}949$ fields accessible by direct XML parsing and 127 recovered by the repairs in Section~\ref{sec:xml}. I tested three structural invariants.
\begin{enumerate}
    \item \textit{Literal coordinate epoch.} All 62 \id{<COOSYS>} elements (60 native and two recovered) specify \id{epoch="2017.5"}, giving $0/142$ literal mismatches. Positions can still refer to individual exposures. \id{GbotObservation} tracks a moving target from ground sites, \id{SsoObservation} gives directions seen from \textit{Gaia}, and \id{OnboardSsoAfDetection} uses the attitude at detection. \id{CommandedScanLaw} gives barycentric pointing directions evaluated at each spacecraft time.
    \item \textit{Reference integrity.} No field points to an undefined system or group. After repair, 66 fields are time-bound, 214 coordinate-bound, and $5{,}796$ unbound.
    \item \textit{Top-level column name and order parity.} All 142 schemas match at this level. Nine columns across \id{NssTwoBodyOrbit}, \id{NssTwoBodyOrbit\allowbreak Supp}, \id{CrowdedField\allowbreak Image}, \id{EpochImage\allowbreak GoldenSample}, and \id{ResidualImage} describe lists or two-dimensional images as one-dimensional arrays. VOParquet 1.0 \S2.3 permits this best-effort fallback \citep{Taylor2025}. Applications needing array shape should consult the binary schema and product definition.
\end{enumerate}
Of $2{,}575$ columns matched across 54 nonempty ARI Heidelberg TAP schema keys, 441 differ in unit spelling. Astropy finds 353 equivalent pairs, 86 custom-unit differences, and two unparsed \id{kelectron / s} strings.

\smallskip\noindent\begin{minipage}{\columnwidth}
The 66 time-bound fields in 35 products share this declaration.
\vspace{2pt}
{\small
\begin{verbatim}
<TIMESYS ID="ref_JD_BARYCENTRIC"
  timeorigin="2455197.5"
  timescale="TCB"
  refposition="BARYCENTER"/>
\end{verbatim}
}
\end{minipage}\par\smallskip
\noindent Across all $6{,}076$ audited fields, those 66 bound fields are the only ones combining \id{ucd="time.epoch"} with \id{unit="d"}; all 66 belong to the $5{,}949$ native definitions and none to the 127 recovered fields. Although the headers alone cannot prove how the exporter works, this exact match suggests an automated rule keyed on those two attributes.

Of the 66 time-bound fields, 34 ($51.5\%$) warrant an override or quarantine: 14 orbital dates, six full-JD candidates, four durations or relative offsets, eight reference-position or timescale conflicts, and two known mission-clock errors. Numerical or documentary evidence backs 28, whereas six are schema extensions covering three secondary epochs (136 populated rows) and three RV fields without nonzero dates. Eight further bound fields act as J2010.0 controls across the primary mission time-series tables plus \id{VariCepheid\dotb orbit\tkub tp} and \id{VariCompactCompanion\dotb t0\tkub \{g,bp,rp\}}. The remaining 24 have no rule and return \id{UNREVIEWED}, leaving them untouched unless audited separately. That residual group includes \id{VariEclipsingBinary\dotb reference\tkub time} and \id{CommandedScanLaw\dotb bjd\tkub fov\{1,2\}}, used below as J2010.0 anchors in Sections~\ref{sec:eclipse} and \ref{sec:timesys_other}, plus four \id{VariCepheid} and \id{VariRrlyrae} \id{reference\tkub time\tkub \{bp,rp\}} fields flagged as always-null in ESA's Known Issues.

Table~\ref{tab:classification} counts each product once, assigning priority to additional defects (\id{NEW-01} through \id{NEW-09}), then core orbital defects (\id{T0-01}), known header/unit issues alone, advisories, and the residual category. The first two groups contain $27/142$ products ($19.0\%$). Table~\ref{tab:defects} lists the overlapping defect families.

\begin{table*}[t]
\centering
\caption{Classification of the 142 Public DR4 Bulk Products}
\label{tab:classification}
\footnotesize
\begin{tabular}{@{}lrr>{\raggedright\arraybackslash}p{9.45cm}@{}}
\toprule
Classification & Products & Share & Scope Summary \\
\midrule
Passed the stated checks & 93 & 65.5\% & No retained defect or table-level advisory in the sampled header \\
Advisories (\id{ADV}) & 20 & 14.1\% & Missing time references (13), minor UCD issues (6), or both (1) \\
Additional defects (\id{NEW-01}--\id{09}) & 20 & 14.1\% & Malformed XML (3), unit or transform errors (4), time defects (11), and UCD errors (2) \\
Core orbital defects (\id{T0-01}) & 7 & 4.9\% & Periastron origin, eclipse references, and angle units \\
Known header/unit issues only & 2 & 1.4\% & \id{ApRvsEpoch} and \id{ApXpEpoch} \\
\midrule
Total & 142 & 100.0\% & $5{,}949$ native and 127 recovered fields ($6{,}076$ in all) \\
\bottomrule
\end{tabular}\par\smallskip
\begin{minipage}{0.96\textwidth}
\footnotesize
\textit{Note.} \id{SsoObservation} enters the additional-defect count once (it has both time-reference and UCD defects; ESA already identified its phase-angle error), and \id{ApEmission} likewise enters once for both its activity-uncertainty and log-accretion unit defects. The 27 affected products exclude known header/unit issues alone, advisory flags, and parser-specific compatibility warnings.
\end{minipage}
\end{table*}

\begin{table*}[t]
\centering
\caption{Defect Families Beyond ESA's DR4 Known Issues of 2026 December 22}
\label{tab:defects}
\scriptsize
\setlength{\tabcolsep}{3pt}
\renewcommand{\arraystretch}{1.17}
\begin{tabular}{@{}ll>{\raggedright\arraybackslash}p{4.2cm}>{\raggedleft\arraybackslash}p{2.75cm}>{\raggedright\arraybackslash}p{6.65cm}@{}}
\toprule
ID & Location & Product & Scope & Finding \\
\midrule
\id{T0-01a} & XML & Seven core orbital products & $6{,}595{,}803$ rows & Periastron dates referenced to J2010.0 instead of J2017.5 \\
\id{T0-01b} & XML & \id{NssTwoBodyOrbit} and supplement & $2{,}376{,}860$ cells & Both eclipse epochs lack references. Only the main table contains populated values. \\
\id{T0-01c} & TAP, XML & \id{NssMultipleOrbits} and supplement & $2{,}623$ angles, $2{,}592$ errors & Velocity units on outer-orbit angles and errors \\
\midrule
\id{NEW-01} & XML & \id{NssAccelerationAstro}, its supplement, \id{GravLensInputList} & $7{,}956{,}211$ rows & Unescaped angle brackets and ampersand cause XML syntax errors. \\
\id{NEW-02} & TAP, XML & \id{ApEmission} & $32{,}708{,}467$ cells & Middle-line activity uncertainties in nm labeled mm \\
\id{NEW-03} & XML, DM & \id{VariMicrolensing} & $1{,}360$ events & Bound durations (and epoch UCDs on \id{te\tkub error}), unbound peak dates, and a parallax reference offset by $5{,}197.5$ d \\
\id{NEW-04a} & XML & \id{ResolvedPairOrbit} and both constrained RV products & $1{,}191$ rows & Three additional PV products share the periastron origin error. \\
\id{NEW-04b/c} & XML & \id{GbotObservation} and both constrained RV products & $6{,}725$ full dates & Full JD bound to J2010.0. The observatory ISO field also has an invalid unit. \\
\id{NEW-05} & TAP, XML & \id{AllSourceRvs} & $38{,}692{,}178$ cells & Velocity unit on dimensionless significance and two sibling UCD errors \\
\id{NEW-06} & TAP, XML & \id{VariAgn} & $3{,}932{,}742$ cells & Missing inverse time in magnitude slopes \\
\id{NEW-07a} & XML & \id{GumSn} & $4{,}862$ rows & Signed days since explosion bound to an absolute epoch \\
\id{NEW-07b} & XML & \id{SsoObservation}, \id{CommandedScanLaw}, \id{OnboardSsoAfDetection}, \id{SsoSource} & 6 fields & Spacecraft times, including UTC and a light-time-corrected reference, bound to barycentric TCB \\
\id{NEW-07c} & XML, DM & \id{SsoXpEpochSpectrum} & $31{,}197$ transits tested in bin 00 & BP and RP follow spacecraft reception despite barycentric declarations in both sources. \\
\id{NEW-08} & TAP, XML & \id{ApHot}, \id{ApXpSupp}, \id{SsoObservation} & 8, 9, and 1 fields & Magnetic-field or generic tags for extinction quantities (two ratio uncertainties XML-only), radius tags for stellar masses, and magnitude tag on \id{g\tkub flux} (XML) \\
\id{NEW-09} & XML, DM & \id{McmcSamplesGspPhot}, \id{ApEmission} & $1{,}456{,}700$ draws tested in RG0; 3 accretion fields & Both sources describe \id{logage} and \id{massaccrrate\tkub espcs\{,\tkub lower,\tkub upper\}} as $\log_{10}$ values but assign linear \id{yr} and \id{solMass.yr**-1}. \\
\bottomrule
\end{tabular}\par\smallskip
\begin{minipage}{0.96\textwidth}
\footnotesize
\textit{Note.} The counts refer to different units of analysis and can overlap. For \id{NEW-07b}, XML disagrees with the DM on the reference position (and UTC scale) across all four products. For \id{NEW-07c}, XP timing contradicts both barycentric declarations. PV denotes Performance Verification.
\end{minipage}
\end{table*}

\section{The Periastron Time Origin}
\label{sec:orbital}

\subsection{Exposure Across 6,596,994 Primary Solutions}

\begin{table*}[t]
\centering
\caption{Periastron Offsets and Evidence for J2017.5 Across the Ten Orbital Products}
\label{tab:orbital10}
\scriptsize
\setlength{\tabcolsep}{2.3pt}
\renewcommand{\arraystretch}{1.14}
\begin{tabular}{@{}l>{\raggedright\arraybackslash}p{2.05cm}rrrrr>{\raggedright\arraybackslash}p{2.80cm}@{}}
\toprule
Product & Primary field & Rows & Min (d) & Median (d) & Max (d) & $|t|\le P/2$ & Evidence \\
\midrule
\id{NssTwoBodyOrbit} & \id{t\tkub periastron} & 5,901,111 & $-3{,}117.31$ & $-0.0004$ & $+3{,}495.04$ & 99.9994\%$^a$ & RV \\
\id{NssTwoBodyOrbitSupp} & \id{t\tkub periastron} & 37,603 & $-2{,}767.58$ & $-0.154$ & $+2{,}830.12$ & 100\% & RV + AL \\
\id{RvsTwoBodyOrbit} & \id{t\tkub periastron} & 638,966 & $-1{,}580.64$ & $-0.262$ & $+1{,}502.88$ & 100\% & RV + 33,219 tie \\
\id{BhTwoBodyOrbit}$^d$ & \id{t\tkub periastron} & 126 & $-1{,}156.81$ & $-2.007$ & $+1{,}201.78$ & 100\% & RV and AL \\
\id{NssMultipleOrbits} & \id{t\tkub periastron} ($+2{,}589$)$^c$ & 16,681 & $-2{,}357.03$ & $-0.013$ & $+2{,}291.91$ & 100\% & RV + 18/19 sec.\ tie \\
\id{NssMultipleOrbitsSupp} & \id{t\tkub periastron} ($+37$) & 1,153 & $-2{,}128.26$ & $+0.006$ & $+2{,}021.46$ & 100\% & 70/70 RVS tie (sec.\ schema) \\
\id{RvCombinedOrbitalSolutions}$^d$ & \id{t\tkub periastron1} ($+11$) & 163 & $-4{,}225.87$ & $+17.35$ & $+2{,}819.89$ & 76.7\% & 10/10 ext.\ RV tie (sec.\ schema) \\
\id{ResolvedPairOrbit}$^{d,e,g}$ & \id{t\tkub periastron} & 480 & $-7{,}653.57$ & $-1{,}200.94$ & $+266{,}024.48$ & 80.4\% & 34/34 pairs ($13.75$ vs.\ $169.91$ mas) \\
\id{RvConstrainedSingleSystems}$^{d,e}$ & \id{t\tkub periastron} & 546 & $-10{,}816.69$ & $-7.20$ & $+1.055\times10^9$ & 99.63\%$^b$ & RV dates, 387 solutions \\
\id{RvConstrainedMultipleSystems}$^{d,e}$ & \id{t\tkub periastron1} ($+88$) & 165 & $-1{,}069.83$ & $+4.29$ & $+1{,}014.80$ & 100\% & RV dates, 111 solutions (secondary by schema) \\
\midrule
Total & 10 primary & 6,596,994$^f$ & --- & --- & --- & --- & 4 secondary fields \\
\bottomrule
\end{tabular}\par\smallskip
\begin{minipage}{0.96\textwidth}
\footnotesize
\textit{Notes.} Counts in parentheses give populated secondary epochs (2,725 in all). $^a$~All 34 exceptions are variability-induced movers. $^b$~Two epochs fall outside half a period, one at $-10{,}816.69$ d and one at $+1{,}055{,}335{,}040$ d. Excluding the latter leaves $544/545$ inside the interval. $^c$~Three \id{PulsationSB1} rows lack a corresponding outer angle. $^d$~PV product. $^e$~Additional PV product (\id{NEW-04a}). $^f$~The union contains $5{,}732{,}880$ distinct primary IDs. $^g$~Median period $16{,}540$ d. The sky test uses all 34 matched eligible pairs.
\end{minipage}
\end{table*}

For \id{NssTwoBodyOrbit}, the DM (\S25.10.12) measures periastron and eclipse dates from the source reference epoch, J2017.5 TCB (JD $2{,}457{,}936.875$). Here TCB denotes Barycentric Coordinate Time. Table~\ref{tab:orbital10} identifies ten products with periastron offsets, including five Performance Verification (PV) products. In all ten, the periastron fields refer to the J2010.0 system used by \id{RvsEpochParametersSingle} and \id{EpochPhotometry}. The difference between the two candidate origins is $\Delta=7.5\times365.25=2{,}739.375$ d.

I matched 124 candidate transits for three stars by source and transit ID across the RV and astrometric epoch tables. Of these, 122 pass the astrometric cuts. The median delay from the Astrometric Field (AF) to the Radial Velocity Spectrometer (RVS) is $58.24$ s (range 53.62--63.17 s), consistent with focal-plane transit. Any common additive origin cancels. I take the J2010.0 origin for RV transit times from the DM and XML and test periastron separately against full dates and sky positions.

Define $W(x)=((x+0.5)\bmod 1)-0.5$. Using the XML origin changes the nominal orbital phase by $|W(\Delta/P)|$. For HD~14787 the change is only $0.045$ cycle because most of the error spans whole periods. For \textit{Gaia} BH1 ($P=185.4246$ d), the offset equals 15 revolutions minus $42.0$ d ($0.226$ cycle).

I evaluated this displacement for all $6{,}596{,}994$ primary solutions. It exceeds 0.10 cycle for $5{,}306{,}557$ ($80.44\%$) and 0.25 cycle for $3{,}351{,}737$ ($50.81\%$). Taking the largest displacement per distinct \id{source\tkub id} gives $4{,}645{,}526$ ($81.03\%$) and $2{,}956{,}530$ ($51.57\%$), respectively, out of $5{,}732{,}880$ IDs. These fractions measure sensitivity to an origin error. Circular solutions also have a phase convention even though periastron is physically undefined (Section~\ref{sec:eclipse}).

\subsection{Velocity, Astrometric, and Sky-Position Tests}

\begin{figure*}[t]
\centering
\includegraphics[width=0.95\textwidth]{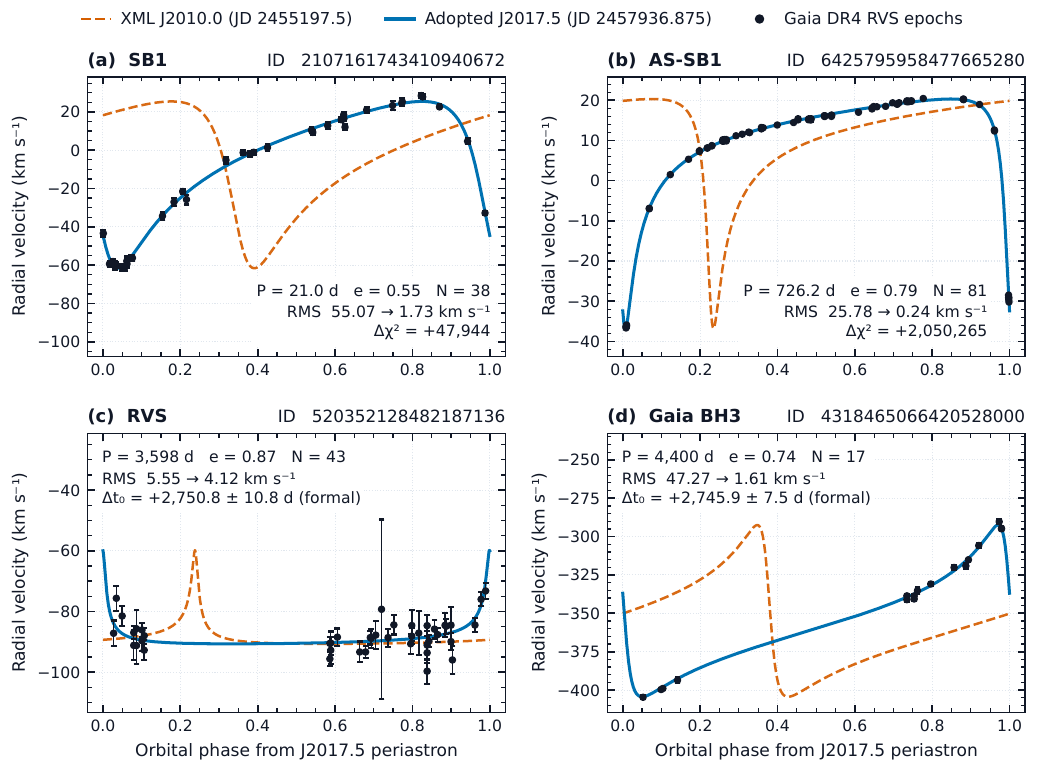}
\caption{Radial velocities folded on the J2017.5 phase axis. The solid blue and dashed vermilion curves use the same orbital elements with periastron measured from J2017.5 and J2010.0, respectively. Panels (a) and (b) show an SB1 and an \id{AstroSpectroSB1} in \id{NssTwoBodyOrbit}. The periods in (c) and (d), a spectroscopic orbit and BH3, exceed the $2{,}739.375$ d difference between origins. The uncertainties on the individual offsets are conditional on fixed elements.}
\label{fig:tperi}
\end{figure*}

\begin{figure*}[t]
\centering
\includegraphics[width=0.98\textwidth]{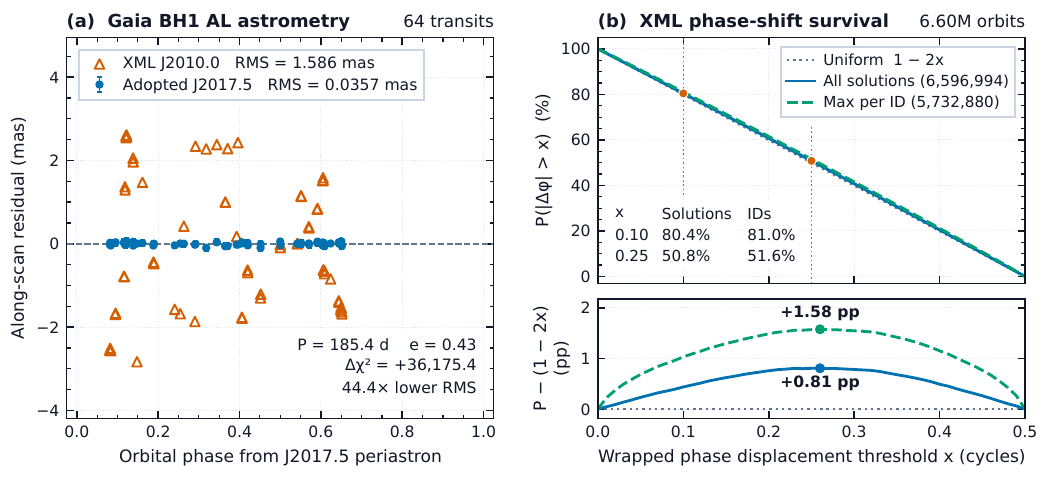}
\caption{(a)~Residuals for 64 retained AL transits of BH1 after fitting five astrometric nuisance parameters at each origin. The unweighted rms falls from 1.586 mas (J2010.0, open triangles) to 0.0357 mas (J2017.5, filled circles). Shared error bars include a 0.05 mas floor in quadrature. (b)~Fraction exceeding each absolute wrapped phase displacement for all $6{,}596{,}994$ primary solutions (solid) and the maximum per source for $5{,}732{,}880$ distinct IDs (dashed). The dotted line is the uniform-phase expectation $1-2x$. The lower strip shows the excess $P-(1-2x)$ in percentage points (pp); dots mark the 0.01-cycle grid maxima at $x=0.26$ ($+0.81$ and $+1.58$~pp, versus $+0.81$ and $+1.57$~pp at $x=0.25$).}
\label{fig:bh1_phase}
\end{figure*}

Figure~\ref{fig:tperi} compares four fixed orbital models with the RV measurements. All 14 RV systems and all three along-scan (AL) astrometric systems prefer J2017.5, with BH1 entering both tests to yield 16 distinct sources (Table~\ref{tab:benchmarks}). Figure~\ref{fig:bh1_phase} shows the astrometric comparison for BH1 and the phase displacement distribution for the full orbital catalog.

For velocities in \id{RvsEpochParametersSingle} at times $t_{\rm obs}$ in days from J2010.0, I evaluate the fixed Keplerian model at phase
\begin{equation}
\phi_{\mathrm{trial}} = \left(\frac{t_{\mathrm{obs}} - t_{\mathrm{peri}} - \delta}{P}\right) \bmod 1,
\label{eq:rv_phase}
\end{equation}
where $\delta$ is the trial periastron origin minus \id{J2010.0} ($\delta = 0$ under XML \id{J2010.0}; $\delta = +2{,}739.375\,$d under adopted \id{J2017.5}).

\paragraph{RV sample and sensitivity to orbital elements}
The 14 systems span five products and periods of 11.9--4,400 d, with both Keplerian terms summed under one systemic velocity for the double orbit \id{SB1SB1}. Of 571 raw transits, 547 have valid RV flags, finite times and velocities, and positive uncertainties; requiring null or $<0.25$ \id{rv\tkub outlier\tkub probability} leaves 531. With catalog elements fixed, the summed $\chi^2$ falls from $3{,}166{,}932.26$ at J2010.0 to $895.23$ at J2017.5, so $\Delta\chi^2 \equiv \chi^2_{\mathrm{J2010.0}} - \chi^2_{\mathrm{J2017.5}} = 3{,}166{,}037.03$, or $3{,}166{,}569.32$ across all 547 transits. Because the orbits and measurements share \textit{Gaia} data, these comparisons are conditional on fixed elements.

The ten Coordination Unit 4 (CU4) and PV systems give $\chi^2/N=1.292$ across 403 RVs at J2017.5, with one retained BH1 residual of $+51.34$ km s$^{-1}$ contributing 17.88 of its total $\chi^2=44.97$ across 19 RVs. The four Coordination Unit 6 (CU6) systems in \id{RvsTwoBodyOrbit} yield $\chi^2/N=2.927$ for 128 RVs. For the three shorter CU6 orbits, catalog \id{t\tkub periastron\tkub error} values of 1.04--1.32 d exceed the best-minimum conditional curvature errors by roughly $3$--$10\times$ (roughly $5$--$10\times$ when using the nearby local minimum for \id{2107461291609455744}). For \id{3848734178359438976}, whose curvature error is $0.106$ d, shifting periastron earlier by one catalog standard deviation, $1.113$ d, lowers $\chi^2$ from 142.53 to 58.45 at fixed origin.

Two high signal-to-noise binaries supply $95.0\%$ of the total $\Delta\chi^2$. Without them, all 12 remaining systems support J2017.5 across 369 RVs with $\Delta\chi^2=158{,}421.4$; dropping the four CU6 orbits as well leaves eight systems that all agree with J2017.5 across 241 RVs ($\chi^2/N=1.075$, $\Delta\chi^2=125{,}837.6$). Table~\ref{tab:sensitivity} adds two alternative RV selections, where the 833-RV fit shifts by $-3.14$ h relative to $\Delta$ when it includes two CU6 systems with large residuals.

\paragraph{Long-period systems and joint offset}
The $3{,}598$ d CU6 binary and $4{,}400$ d BH3 have largest unsampled phase gaps of 0.480 and 0.593 cycle, respectively. Their local offset fits give $2{,}750.76\pm10.77$ d and $2{,}745.93\pm7.50$ d with formal errors. Each orbit admits aliases separated by its period. I therefore searched for a common offset on a grid from $-4{,}000$ to $+6{,}000$ d in steps of $0.05$ d. The refined minimum for 14 systems is $2{,}739.3602$ d ($\chi^2=892.93$). After removing the two dominant systems it is $2{,}739.3610$ d ($\chi^2=632.00$), 74 s away. For that subset the best competing minimum beyond 5 d lies at $-1{,}453.876$ d, higher by $\Delta\chi^2=20{,}626.8$.

Relative to the 14-system optimum, leaving out the \id{SB1SB1} shifts the fitted offset by $-975$ s, dropping CU6 source \id{3848734178359438976} shifts it by $+719$ s, and removing all four CU6 systems shifts it by $+849$ s. Thus, while the J2017.5 preference is stable across sample cuts, the fitted offset moves enough under fixed catalog elements that these tests cannot calibrate the absolute clock.

\paragraph{1D along-scan astrometry}
I retained 267 of 288 transits for BH1 and two \id{NssTwoBodyOrbitSupp} binaries in \id{EpochAstrometryGoldenSample}. After removing multipeak, blended, or incomplete transits, I required at least three CCDs used by the Astrometric Global Iterative Solution (AGIS). Clipping around the transit median at $4\max(1.4826\,\mathrm{MAD},\mathrm{median}\,\sigma)$ removed 23 of $2{,}342$ CCDs. I formed inverse-variance transit means, adding a 0.05 mas floor in quadrature. At the circular mean scan angle $\psi$ east of north, the fixed Thiele--Innes projection is
\begin{equation}
w_{\mathrm{orb}}(t) = (BX + GY)\sin\psi + (AX + FY)\cos\psi,
\label{eq:al_proj}
\end{equation}
where $(X,Y)=(\cos E-e,\sqrt{1-e^2}\sin E)$, $E$ is the eccentric anomaly, and $(A,B,F,G)$ are computed from the catalog Campbell elements $(a,i,\omega,\Omega)$ because the Thiele--Innes columns are absent in \id{BhTwoBodyOrbit} and null for both \id{NssTwoBodyOrbitSupp} targets. I projected five linear nuisance terms ($\Delta\alpha^*,\Delta\delta,\varpi,\mu_{\alpha^*},\mu_\delta$) out of $w_{\rm obs}-w_{\rm orb}$ at each origin. All three systems favor J2017.5, with $\Delta\chi^2_{\rm AL}=40{,}813.5$ including the 0.05 mas floor and $104{,}990.7$ without it. Excluding BH1 leaves $4{,}638$ and $21{,}992$, respectively. The floor changes the weight of unmodeled scatter substantially (Table~\ref{tab:benchmarks}).

\paragraph{Cross-table phase tests}
For the RVS and NSS periastron offsets I compare
\[
\left|W\!\left(\frac{t_{\rm RVS}-t_{\rm NSS}}{P_{\rm NSS}}\right)\right|
\quad\hbox{and}\quad
\left|W\!\left(\frac{t_{\rm RVS}-\Delta-t_{\rm NSS}}{P_{\rm NSS}}\right)\right|.
\]
The common origin gives the smaller residual for $32{,}299/33{,}219$ matches. The signed median of $P_{\rm NSS}W((t_{\rm RVS}-t_{\rm NSS})/P_{\rm NSS})$ is $-39.18$ s. Subtracting $\Delta$ from the NSS operand instead gives $32{,}309$ common-origin wins.

For \id{NssMultipleOrbitsSupp}, all 70/70 primary epochs agree better with the RVS orbits at a common origin, and in \id{RvCombinedOrbitalSolutions} all 10/10 primary epochs match J2017.5 against external RV dates. Two minor DM discrepancies also appear in \id{RvCombinedOrbitalSolutions} (\S25.11.17): $38/163$ primary and $4/11$ secondary epochs lie outside the documented $\pm P/2$ interval, and 11 secondary epochs are populated although the text mentions nine two-companion systems. Among secondary epochs, 18/19 outer orbits in \id{NssMultipleOrbits} align with a common RVS origin, while the \id{SB1SB1} fit offers weaker support ($\Delta\chi^2=2.25$); the other three secondary-epoch rules rely on schema consistency.

The remaining three PV products allow two independent checks (Figure~\ref{fig:defects}b,c). In \id{ResolvedPairOrbit}, 38 pairs satisfy $P<7{,}000$ d and $e>0.35$, and 34 have both components matched in \id{gaia\tkub source}, with the four missing secondaries at period ranks 1, 2, 6, and 7. Evaluating the Campbell orbit at J2017.5 and minimizing the observed-minus-model sky vector over both orientation signs cuts the median residual from $169.91$ mas under J2010.0 to $13.75$ mas under J2017.5. All $34/34$ matched pairs improve at J2017.5, and 33 fall below 50 mas.

For \id{RvConstrainedSingleSystems}, holding the external epoch \id{t0\tkub rv} at its full JD and comparing absolute wrapped phase residuals selects J2017.5 in $346/387$ solutions and for every tested solution of $303/341$ sources. In \id{RvConstrainedMultipleSystems}, the corresponding counts are $107/111$ solutions and $58/60$ sources.

With period match $r=|P/p_{\rm rv}-1|$ against the external RV period and fractional epoch error $u=\id{t\tkub periastron\tkub error\tkub p}/P$, 38 of the 41 single-system solutions that lean toward J2010.0 have $u>0.05$. Restricting to well-matched periods with $r<0.002$ raises J2017.5 agreement to $151/152$ solutions ($99.34\%$) for $u<0.05$ and $102/103$ ($99.03\%$) for $e>0.3$. The sole exception in both subsets, HD~108341 (\id{5842782219960409728}), is effectively a tie rather than evidence for J2010.0, with wrapped residuals of $-0.287$ versus $+0.283$ cycle. Because these comparisons involve repeated sources and shared RV constraints, they act as consistency diagnostics rather than independent trials.

\needspace{5\baselineskip}
\subsection{Eclipse Epochs and Conjunction Geometry}
\label{sec:eclipse}

The two eclipse dates in \id{NssTwoBodyOrbit} carry \id{unit="d"} and \id{ucd="time.crossing"} but omit \id{ref} (\id{T0-01b}). Both are populated for $1{,}188{,}430$ rows and empty throughout the supplement. In 100 matched \id{VariEclipsingBinary} systems, I minimized the mean absolute wrapped phase discrepancy over both eclipse label assignments (34 swaps). Referencing the NSS eclipses to J2017.5 and the variability epochs to J2010.0 reduces the median from 0.1324 to 0.00047 cycle. All 100 matches improve.

At exact $e=0$, all $1{,}142{,}952$ eclipsing rows have $\omega=0$ and place primary and secondary eclipses 0.25 and 0.75 cycle after \id{t\tkub periastron}, modulo one cycle. Because DM \S25.10.12 mentions primary eclipse when eccentricity is \emph{null}, reading that word as zero would introduce a quarter-period error; pipelines should therefore use the eclipse columns directly.

For the $45{,}478$ eccentric cases the catalog conjunction convention $f+\omega=\pi/2,3\pi/2$ reproduces the stored phases to floating-point precision (maximum error $8.9\times10^{-16}$ cycle). On a non-edge-on eccentric orbit the projected separation also depends on the changing radius. Minimizing $[1-\sin^2 i\,\sin^2(f+\omega)]/(1+e\cos f)^2$ for \id{6054828191367908864} shifts the minima relative to the catalog epochs by $-9.998$ min for the primary and $+4.381$ min for the secondary. This geometric difference persists at the correct origin.

\subsection{Full Julian Dates, Observatory UTC, and Field Flags}

Three products bind $6{,}725$ full JDs to an additional $2{,}455{,}197.5$ d ($6{,}721.96$ Julian years). In \id{GbotObservation}, DM \S25.5.4 specifies mid-exposure UTC at the observatory with 0.1 s precision and 0.01 s resolution. All $6{,}226$ live rows provide full JD and ISO timestamps spanning JD $2{,}456{,}854.6$--$2{,}458{,}795.6$, starting on 2014 July 16, so 25 records precede the 2014 July 25 start in the DM \S25.5.4 overview. Comparing elapsed time since UTC midnight yields differences below 0.47 ms, verifying serialization consistency without testing absolute clock accuracy.

In XML, \id{obs\tkub time\tkub iso} has the invalid unit \id{?ISOTime\aq} and no \id{xtype}. Live ESA TAP instead serves \id{gaiadr4\dotb gbot\tkub observation\dotb obs\tkub time\tkub iso} with the valid quoted custom VOUnit \id{\aq ISOTime\aq}, accepted by Astropy 8.0.3, so the leading \id{?} arises in VOParquet export. Following DALI 1.1 \S3.3.3 \citep{Dowler2017} and VOTable 1.5 \S3.5 \citep{Ochsenbein2025}, the string field should drop the unit, switch from \id{unicodeChar} to \id{char} with \id{arraysize="*"} and \id{xtype="timestamp"}, and bind to UTC/\id{TOPOCENTER} \id{iso\_utc} without \id{timeorigin}. The numeric \id{obs\tkub time\tkub jd} should bind to UTC/\id{TOPOCENTER} \id{jd\_utc} with \id{timeorigin="JD-origin"}, keeping the telescope and observatory identifiers intact.

In the constrained RV tables, 388 nonzero \id{t0\_rv} entries in \id{RvConstrainedSingleSystems} span JD $2{,}411{,}054.5$--$2{,}464{,}881.0$, and 111 nonzero \id{t0\_rv1} entries in \id{RvConstrainedMultipleSystems} span JD $2{,}440{,}041.0$--$2{,}463{,}786.4$. The remaining 158 and 54 exact zeros should be masked as missing, while \id{t0\tkub rv2} through \id{t0\_rv4} contain no nonzero dates and should be held for review; these full-JD checks likewise leave the external RV timescale undetermined.

In \id{RvConstrainedSingleSystems}, \id{m2\tkub lower} estimates the secondary mass under zero secondary flux (DM \S25.11.19). Nine values across seven sources are negative, reaching as low as $-9.2073\times10^{16}\,M_{\rm Jup}$, and excluding them leaves 340 of 381 phase comparisons agreeing with J2017.5. A separate flag catches the $+1{,}055{,}335{,}040$ d periastron in one solution for \id{5300239064919282816}, whereas the other two solutions for that star have normal offsets of $-98.67$ and $-49.20$ d that a source-wide veto would wrongly discard.

\needspace{7\baselineskip}
\section{Malformed VOParquet XML}
\label{sec:xml}

Both XML parsers from Section~\ref{sec:methods} read 139 of the 142 sampled headers without syntax errors and reject the same three products (\id{NEW-01}). Those three tables total $7{,}956{,}211$ rows, with $20{,}249$ rows in the inspected shards, and two targeted escapes recover all 127 affected field definitions.

In \id{NssAccelerationAstro} and its supplement, the description of \id{flux\tkub factor\tkub cms\tkub vim} contains the literal text \id{Fcms / <Fg> flux factor}. A parser reads \id{<Fg>} as an unclosed tag. In \id{GravLensInputList}, a bibliographic code in the table description contains an unescaped ampersand. Replacing the former token with \id{\&lt;Fg\&gt;} and the substring \id{2021A\&A} with \id{2021A\&amp;A} restores the intended text. The helper verifies the table and description context before editing a copy of the XML (Appendix~\ref{app:contract}).

\needspace{8\baselineskip}
\section{Physical Units and UCDs in TAP and VOParquet}
\label{sec:units}

The same erroneous unit appears in both TAP and XML across $71{,}405{,}860$ populated cells in four products, with two AGN slope columns adding another $3{,}932{,}742$ cells whose time denominator remains uncertain. Where the live DM repeats a suspect unit in its column headings \citep[\S\S25.2.5, 25.4.4, 25.10.6]{GaiaDR4Docs2026}, algebraic identities and sibling fields settle the true physical scale.

\begin{figure*}[tp]
\centering
\includegraphics[width=0.98\textwidth]{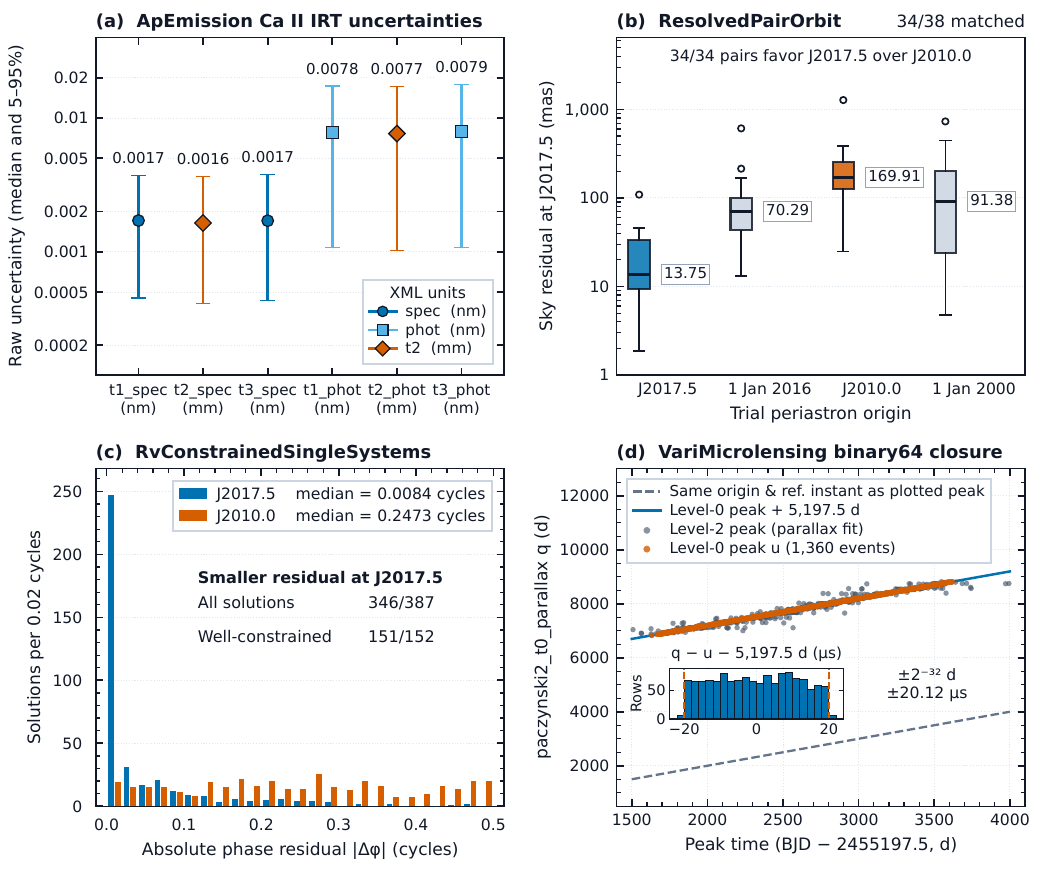}
\caption{Four tests of the stored quantities. (a)~Median and 5th--95th percentiles of \id{ApEmission} \id{spec} ($N=6{,}774$) and \id{phot} ($N=42{,}172$) uncertainties in representative shard \id{ApEmission\tkub 000\tkub 001\tkub 001} (the \id{espcs} channel is omitted from the panel and verified via the seven-row algebraic closure in Section~\ref{sec:units}). The middle line is labeled mm in both plotted groups. (b)~Sky residuals for the 34 matched pairs among 38 eligible \id{ResolvedPairOrbit} systems. All 34 favor J2017.5 (median 13.75 mas) over J2010.0 (169.91 mas). The January 1.0 trials in 2016 and 2000 give 70.29 and 91.38 mas. Boxes span the interquartile range, whiskers extend to the most extreme values within 1.5 such ranges of the box, and circles show more distant values. (c)~Absolute phase residuals for 387 single-system solutions with the external RV date held fixed. The median falls from 0.2473 to 0.0084 cycle. J2017.5 wins in 346 cases and in 151 of 152 with $r<0.002$ and $u<0.05$. (d)~Microlensing parallax reference $q$ versus level-0 and level-2 peak times. The diagonal assumes both a common origin and the same reference instant as the plotted peak. The level-0 peak plus $5{,}197.5$ d reproduces $q$ within $20.12\,\mu$s for all 1,360 events (inset).}
\label{fig:defects}
\end{figure*}

\paragraph{Calcium activity uncertainties (\id{NEW-02})}
Among all $6{,}076$ audited fields, the only three \id{mm} units sit on \id{ApEmission} uncertainties for the middle \ion{Ca}{2} infrared triplet line at 854.2 nm. DM \S25.4.4 prints mm in those headings while using nm for the indices, flanking uncertainties, and combined uncertainty, yet the raw middle-line values match the nm scale of the other two lines (Figure~\ref{fig:defects}a). Across seven populated rows spanning all three input methods, $\sqrt{\sigma_1^2+\sigma_2^2+\sigma_3^2}/3$ reproduces the combined uncertainty to $7.56\times10^{-12}$ nm, so rescaling $\sigma_2$ from mm to nm would inflate it by $10^6$ (and $\sigma_2^2$ by $10^{12}$). The $32{,}708{,}467$ affected cells should be relabeled in nm without rescaling, and all nine triplet uncertainty UCDs need the leading \id{stat.error;} token.

\paragraph{Dimensionless significance (\id{NEW-05})}
Of 33 fields tagged \id{stat.snr}, only \id{AllSourceRvs\dotb scan\tkub angle\tkub signal\tkub significance} carries a unit: DM \S25.2.5 attaches a velocity heading even though its text defines a dimensionless statistic. The velocity unit should be removed from all $38{,}692{,}178$ non-null significance values. By contrast, \id{scan\tkub angle\tkub signal\tkub amplitude} in \id{km.s**-1} (tagged \id{pos.posAng}) and \id{grvs\tkub mag\tkub amplitude\tkub robust} in \id{mag} (tagged \id{stat.error\scb spect.dopplerVeloc.opt\scb em.opt.I}) have valid units that should be kept despite their wrong UCDs (Section~\ref{sec:workarounds}).

\paragraph{AGN slopes (\id{NEW-06})}
In \id{VariAgn}, the descriptions of \id{linear\tkub trend} and \id{max\tkub slope} define slopes across $1{,}966{,}371$ rows, yet both columns declare \id{mag} and \id{phot.mag} without an inverse time unit. I propose \id{arith.rate;phot.mag} and provisionally $\mathrm{mag\,d^{-1}}$, pending confirmation of the time denominator by the Data Processing and Analysis Consortium (DPAC).

\paragraph{Outer-orbit angles (\id{T0-01c})}
DM \S25.10.6 assigns velocity units to the outer argument of periastron and its uncertainty across both \id{NssMultipleOrbits} tables, although the prose defines an angle whose inner-orbit counterpart is in degrees. The $2{,}623$ populated angles span $0.000^\circ$--$359.744^\circ$. On \id{5004137766041813888}, treating the outer angle as radians raises the 43-RV $\chi^2$ from 28.84 to $1{,}039.48$. Of $2{,}592$ uncertainties, 98 reach $360^\circ$ or more, including 91 at the candidate sentinel $\mathrm{float32}(10^{10}\times180/\pi)=572{,}957{,}786{,}112.0$; clients should leave error magnitudes unwrapped and flag the seven other large values.

\paragraph{Incompatible UCDs (\id{NEW-08})}
In \id{ApHot}, the four $A_V$ and $E(B-V)$ magnitude columns and uncertainties are tagged \id{phys.magField}, whereas the four dimensionless $R_0$ and $R_V$ columns and uncertainties use bare \id{phys}. Local XML confirms all eight tags, and ESA TAP confirms the six queried columns (the two ratio uncertainties were audited from XML and the DM alone; Section~\ref{sec:methods}). Across six cached rows, $A_V=R_V E(B-V)$ holds within $2.39\times10^{-8}$ mag, supporting \id{phys.absorption\scb em.opt.V}, \id{phot.color.excess\scb em.opt}, and \id{phys.absorption\scb arith.ratio}, prefixed with \id{stat.error;} for uncertainties. Similarly, the nine \id{ApXpSupp} mass fields have radius UCDs alongside \id{solMass} units; across 32 matched sources, selecting the atmospheric library in \id{ApXp} reproduces the masses and bounds exactly, indicating \id{phys.mass} for the three central values and \id{phys.mass;stat.value} for the six bounds. In \id{SsoObservation}, the XML header tags \id{g\tkub flux} as \id{phot.mag\scb stat.mean} even though its unit is \id{\aq electron\aq.s**-1} and \id{g\tkub flux\tkub error} uses \id{stat.error\scb phot.flux}, so clients should keep the flux unit and adopt \id{phot.flux\scb stat.mean}.

Standalone UCD errors enter \id{NEW-08} when the primary UCD names an incompatible physical domain or bare \id{phys} on an observable: \id{ApHot}, \id{ApXpSupp}, and \id{SsoObservation\dotb g\tkub flux}. The two domain-mismatched UCDs in \id{AllSourceRvs} stay under \id{NEW-05}, and sibling uncertainty UCDs coupled to \id{NEW-02} (\id{activityindex\tkub t\{1,3\}}) and \id{NEW-03} (\id{paczynski*\tkub te\tkub error}) are bundled in the JSON ruleset. The \id{phot.flux} UCDs on the fit-statistic columns \id{Vari\allowbreak Microlensing\dotb paczynski2\tkub chi2\{,\allowbreak \tkub dof\}}, along with remaining secondary or missing-prefix mismatches, are tracked as advisories (Section~\ref{sec:advisories}).

\needspace{6\baselineskip}
\section{Other Time Systems and Stellar Ages}
\label{sec:timesys_other}

\subsection{Microlensing Durations and Reference Dates}

In all $1{,}360$ \id{VariMicrolensing} events (\id{NEW-03}, Figure~\ref{fig:defects}d), the Einstein crossing times \id{paczynski\{0,1,2\}\tkub te} are durations with medians of 51.33, 54.49, and 54.38 d. Their \id{time.epoch} tags and time-system links would mistakenly add an absolute origin to these intervals, and their uncertainties \id{paczynski\{0,1,2\}\tkub te\tkub error} likewise use \id{stat.error\scb time.epoch}. Both sets should be left unshifted and relabeled \id{time.scale} and \id{stat.error\scb time.scale}, respectively, whereas the three \id{tmax} peak epochs lack \id{<TIMESYS>} links even though they store days since J2010.0.

The parallax reference $q=\id{paczynski2\tkub t0\tkub parallax}$ also lacks a reference link. The DM (\S25.19.11) specifies $\mathrm{BJD}_{\mathrm{TCB}}-2{,}455{,}197.5$ for all four epochs. Let $u=\id{paczynski0\tkub tmax}$. Exact rational differences of the stored binary64 numbers for all $1{,}360$ rows satisfy
\begin{equation}
\varepsilon = (q - u) - 5{,}197.5\,\mathrm{d},
\qquad |\varepsilon| \le 2^{-32}\,\mathrm{d} \simeq 20.12\,\mu\mathrm{s}.
\label{eq:micro_resid}
\end{equation}
This bound equals half of one binary64 unit in the last place at full JD, attained by three events on the negative side and five on the positive. Equivalently, in IEEE-754 binary64 arithmetic, \id{(q + 2450000.0) == (u + 2455197.5)} holds bit-for-bit (0 ULP) for all $1{,}360/1{,}360$ events, with every stored $u$ an exact multiple of $2^{-31}\,$d versus only $8/1{,}360$ for $q$. Given the documented origin of the level-0 peak, this numerical identity supports adding $2{,}450{,}000.0$ d to raw $q$ rather than $2{,}455{,}197.5$ d, which would shift the reference $5{,}197.5$ d late. The timescale and reference position of $q$ remain independently unverified.

The reference instant need not coincide with the peak of the parallax fit. After subtracting $5{,}197.5$ d from $q$, only 611 level-1 and 204 level-2 peaks agree to $10^{-3}$ d (median absolute differences 0.0066 and 6.58 d). The UCDs on \id{paczynski2\tkub chi2} and \id{paczynski2\tkub chi2\_dof} also describe flux quantities rather than fit statistics.

\needspace{6\baselineskip}
\subsection{Durations and Reference Positions}

In \id{GumSn}, \id{epoch} records a signed interval from the simulated explosion ($-20$ to $+106$ d), yet the XML binds it as an absolute date. Even the right numerical origin can still yield the wrong timestamp, as seen in two other products. Across $5{,}000$ \id{SsoObservation} TAP rows, \id{epoch} minus \id{epoch\tkub utc} spans 85.56--90.25 s, matching TCB minus UTC at \textit{Gaia}, while in $5{,}000$ \id{CommandedScanLaw} rows \id{bjd\tkub fov1} minus \id{jd\tkub time} spans $-362.87$ to $+362.91$ s. Although all three spacecraft fields share the JD $2{,}455{,}197.5$ origin, binding them to barycentric TCB erases their reference position and, for UTC, their timescale as well.

\subsection{Solar System Clocks and MCMC Log-Ages}
\label{sec:solar}

\begin{figure*}[t]
\centering
\includegraphics[width=0.93\textwidth]{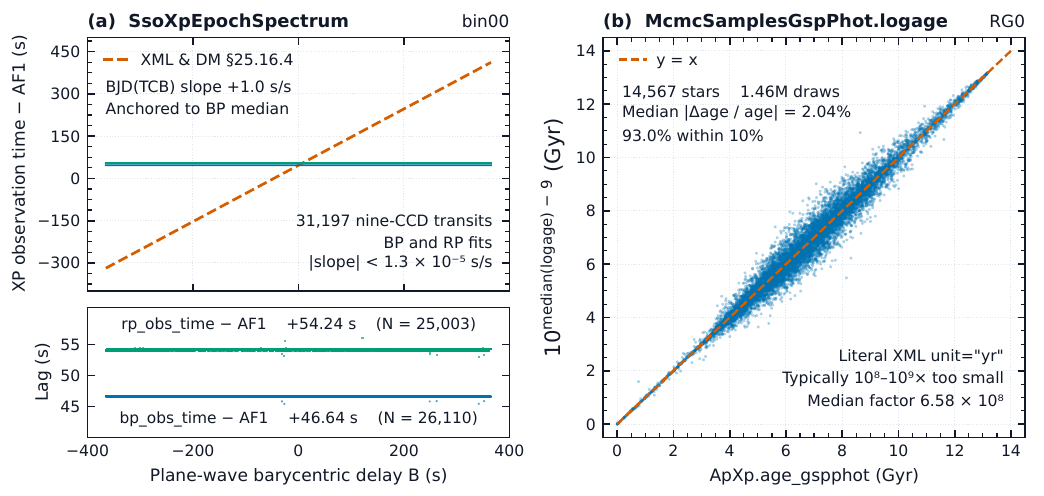}
\caption{Spacecraft timing and logarithmic stellar ages. (a)~In bin 00 the fitted BP and RP delays remain nearly constant as the projected barycentric delay $B$ varies. The dashed line shows a unit slope anchored to the BP median at $B=0$. The enlarged strip shows every available band measurement from the $31{,}197$ nine-CCD matches, including single-band cases. (b)~Ages from the median of 100 \id{logage} draws per star compared with \id{ApXp} in row group 0. The diagonal is equality in Gyr. The ages agree with both descriptions in (b). The delays contradict both barycentric declarations in (a).}
\label{fig:xp_age}
\end{figure*}

Four remaining products complete the 27 affected tables across three failure modes. In \id{OnboardSsoAfDetection} and \id{SsoSource}, XML and the DM disagree on the time reference position, whereas in \id{McmcSamplesGspPhot} both omit the logarithm from the age unit. In \id{SsoXpEpochSpectrum}, measured transit delays contradict the barycentric declaration shared by both sources (Figure~\ref{fig:xp_age}).

\paragraph{Sky Mapper and asteroid reference epochs}
The DM (\S25.11.15) defines \id{OnboardSsoAfDetection\dotb epoch} at Sky Mapper detection on \textit{Gaia}. XML specifies \id{BARYCENTER}. In bin 00, all $80{,}228$ detections matched by \id{transit\tkub id} precede the first astrometric CCD measurement. For the $28{,}575$ nine-CCD transits, median Sky Mapper minus first-CCD delays are $-9.866$ and $-5.006$ s in the two fields of view, consistent with spacecraft timing.

The DM (\S25.16.3) also specifies a \textit{Gaia}-centric convention for \id{SsoSource\dotb epoch\tkub state\tkub vector}. Across all four bin 00 shards, all $13{,}820/13{,}820$ positive epochs equal $\lfloor(t_{\min}+t_{\max})/2\rfloor$ in reduced days, using the earliest and latest CCD times per source. I excluded $8{,}032$ zeros from this test. The same section defines \id{ref\tkub epoch\tkub phot} from the first accepted photometric inversion transit with asteroid-to-\textit{Gaia} light time already subtracted. A second light-time correction would duplicate that subtraction. Both fields carry the XML barycentric reference.

\paragraph{XP reception times}
In \id{SsoXpEpochSpectrum}, XML and the DM (\S25.16.4) assign barycentric times to \id{bp\tkub obs\tkub time} and \id{rp\tkub obs\tkub time}. I joined the first row group (RG0) of shard 001 to \id{SsoObservation} by source and transit ID in bins 00, 01, and 10. For transits covering all nine AF strips I measured the delay of each available blue or red photometer band (BP or RP) from the earliest CCD (AF1). If only the XP time includes the plane-wave barycentric correction
\[
 B=\boldsymbol{r}_{\mathrm{Gaia}}\cdot\hat{\boldsymbol{n}}/c,
\]
the delay should have slope $+1$ against $B$, up to changes in the instrumental lag. Here $\boldsymbol{r}_{\mathrm{Gaia}}$ is the barycentric spacecraft position at AF1 and $\hat{\boldsymbol{n}}$ is the observed sky direction.

In bin 00 the $31{,}197$ nine-CCD matches yield $26{,}110$ BP delays with median $+46.64$ s and $25{,}003$ RP delays with median $+54.24$ s. The absolute least-squares slopes with free intercepts are below $1.3\times10^{-5}$ s/s in both bands in all three bins. For an opposite-sky test I paired the highest and lowest $B$ for each asteroid with both bands measured and extrema above $+300$ and below $-300$ s. Across $1{,}008$ such pairs in bin 00, median $\Delta B=+698.7$ s, yet the median changes in BP and RP lag are only $-0.035$ and $+0.147$ s.

The spacecraft hardware clock provides an independent check. I decoded OBMT from bits 17--58 of \id{transit\tkub id} (least significant bit numbered zero) in units of $204{,}800$ ns and removed an affine trend in OBMT from each band time minus the decoded clock. For bin 00 nine-CCD transits, the 5th--95th percentiles span $[-0.037,+0.038]$ s for BP and $[-0.164,+0.135]$ s for RP (roughly $\pm0.04$ and $\pm0.16$ s). Combined with the sky test, these residuals support \textit{Gaia}-centric reception times by ruling out the direction-dependent plane-wave term, while leaving absolute clock calibration untested.

\paragraph{Posterior stellar ages and logarithmic accretion rates}
In \id{McmcSamplesGspPhot}, both the XML \id{<DESCRIPTION>} and DM \S25.4.13 describe \id{logage} as a logarithmic age, yet the unit labels drop the transform, giving \id{unit="yr"} in XML and \id{Time[year]} in the DM heading. Matching row group 0 one-to-one against \id{ApXp} yields $14{,}567$ stars and $1{,}456{,}700$ Markov chain Monte Carlo (MCMC) draws. For each star, let $m$ be the median of its 100 stored draws and $A$ its \id{age\tkub gspphot} in Gyr. The converted age $10^{m-9}$ Gyr matches $A$ with median $|10^{m-9}/A-1|=2.04\%$, and $13{,}549$ stars ($93.0\%$) fall within $10\%$. Treating the raw values as linear years underestimates stellar ages by a median factor of $6.58\times10^8$; the draws represent $\log_{10}(\mathrm{age}/\mathrm{yr})$ and should be exponentiated only when linear ages are needed.

Across all $6{,}076$ audited fields, only three others pair a logarithmic description with a linear unit: \id{ApEmission\dotb massaccrrate\tkub espcs} and its 16th- and 84th-percentile bounds (\id{\tkub lower}, \id{\tkub upper}). Although their descriptions specify \id{Log10} ESP-CS mass accretion rates and \id{logg\tkub espcs} in the same header already uses VOUnits 1.1 \id{log(cm.s**-2)}, XML declares \id{unit="solMass.yr**-1"} and DM \S25.4.4 prints \id{Mass[SolarMass\dotb year-1]}. Published DR4 schema documentation confirms stored $\log_{10}(\dot{M}/[M_\odot\,\mathrm{yr}^{-1}])$ values spanning $-11.3$ to $-4.54$, so interpreting them linearly yields unphysical negative rates off by $5.2$--$12.4$ dex in magnitude. They should be relabeled \id{log(solMass.yr**-1)} without numeric rescaling; since \id{ApEmission} already enters under \id{NEW-02}, the affected total stays 27/142.

\subsection{Advisories and Controls}
\label{sec:advisories}

Of the 20 advisory products, 14 omit a time reference and seven have minor UCD issues, with \id{GumMw} in both. Those seven cover secondary-qualifier or sub-branch mismatches: harmonic phases in \id{AllSourcePhotometry}, \id{ap} in \id{AsteroidFamilyProperElements}, kinematic velocities in \id{Gbms}, \id{periastron\tkub date} in \id{GumMw}, frequencies in \id{VariClassifierFeature}, and luminosities plus \id{teff\tkub flame\tkub model} in \id{ApRvs} and \id{ApXp}. Both \id{ApRvs} and \id{ApXp} tags are confirmed on ESA TAP yet kept advisory because their primary domain is clear. Outside Table~\ref{tab:classification}'s 20-product \id{ADV} tally, 79 error or uncertainty columns in 21 products lack both \id{stat.error} and \id{stat.stdev} after excluding SNR ratios and rescaling flags: 12 affected, 1 known-issue, 2 advisory, and 6 otherwise-passing products. These include all ten \id{ApEmission\dotb activityflux*\tkub uncertainty} columns, tagged bare \id{spect.index}, alongside the nine \id{activityindex\tkub t*\tkub uncertainty} columns from Section~\ref{sec:units}. Also outside that 20-product tally, because \id{VariMicrolensing} enters under \id{NEW-03}, are the flux UCDs on \id{paczynski2\tkub chi2} (\id{phot.flux\scb stat.param}) and \id{paczynski2\tkub chi2\tkub dof} (\id{stat.error\scb phot.flux\scb stat.param}; Section~\ref{sec:timesys_other}).

An omitted \id{<TIMESYS>} link does not always leave the clock ambiguous. In \id{RvsTransitDescription}, DM \S25.18.5 defines \id{ccd\tkub obs\tkub times} as OBMT nanoseconds, and all $6{,}779{,}700$ tested rows hold three positive entries roughly $+70.61$, $+75.46$, and $+80.32$ s after the OBMT decoded from \id{transit\tkub id}, spaced by $\simeq4.854$ s between CCDs. Converting OBMT to TCB still requires an external calibration.

Among the 61 distinct nonempty unit strings, only the corrupted ISO unit violates VOUnits 1.1 syntax. Unquoted \id{jupiterMass} is an unknown symbol for which VOUnits 1.1 \S2.11 recommends single quotes, \id{\aq jupiterMass\aq}, whereas \id{log(cm.s**-2)} conforms to \S2.9. Under Astropy 8.0.3 with \id{verify=\aq exception\aq}, unquoted \id{jupiterMass} in three VOTable headers becomes an \id{Irreducible\allowbreak Unit} without error, yet 15 headers holding 52 valid \id{log(cm.s**-2)} fields raise \id{W50}. Astropy's standalone strict VOUnit parser (Section~\ref{sec:methods}) rejects both unquoted \id{jupiterMass} (accepting \id{\aq jupiterMass\aq} once quoted) and \id{log(...)}, so \id{log(yr)} and \id{log(solMass\dotb yr**-1)} hit the same \id{W50} and strict-parser failures. Two recognized units, \id{angstrom} on \id{InterstellarMediumSpectra\dotb lambda} and \id{erg} on \id{GbmsMultiples\dotb binding\tkub energy}, are deprecated \citep[Table~2]{Cecconi2023}.

Two negative controls show where overrides must not apply: the 27 populated \id{VariCepheid\dotb orbit\tkub tp} dates and $6{,}224$ dates per band in \id{VariCompactCompanion\dotb t0\tkub \{g,bp,rp\}} match J2010.0 as declared, and the 973 PV \id{argument\tkub periastron\{,1,2\}} values span 0.005--6.280 rad rather than degrees.

\needspace{7\baselineskip}
\section{Client Workarounds and Recommended DPAC Updates}
\label{sec:workarounds}

\subsection{Applying Column-Specific Rules}
Conversion rules should be applied to the raw catalog numbers; if a reader has already shifted a column using the XML time origin, reload the unmodified values first. Tables~\ref{tab:overrides_time} and \ref{tab:overrides_units} separate epoch arithmetic, metadata repairs, and field-level flags.

\begin{table*}[t]
\centering
\caption{Time Origins, Clock Conventions, and Masks for Raw DR4 Fields}
\label{tab:overrides_time}
\scriptsize
\renewcommand{\arraystretch}{0.96}
\setlength{\aboverulesep}{0.14ex}\setlength{\belowrulesep}{0.24ex}
\setlength{\tabcolsep}{2.0pt}
\begin{tabular}{@{} >{\raggedright\arraybackslash}p{3.70cm} >{\raggedright\arraybackslash}p{3.25cm} >{\raggedright\arraybackslash}p{1.90cm} >{\raggedright\arraybackslash}p{3.00cm} >{\raggedright\arraybackslash}p{4.42cm} @{}}
\toprule
Product & Field & XML & Interpretation & Action \\
\midrule
All ten orbital products (Table~\ref{tab:orbital10}) & Only the listed primary fields and four \id{t\_periastron2} fields & J2010.0 TCB & J2017.5 TCB [direct or tie; 3 secondary schema extensions] & Apply Equation~\eqref{eq:conv_j175}. Never shift error columns. \\
\midrule
\id{NssTwoBodyOrbit} and \id{NssTwoBodyOrbitSupp} & \id{eclipse\tkub time\tkub primary}, \id{eclipse\tkub time\tkub secondary} & \id{ref} omitted & J2017.5 TCB [tie; schema extension in supp.] & Apply Equation~\eqref{eq:conv_j175} to populated dates. Both columns are empty in the \id{\_supp} table. \\
\midrule
\id{EpochPhotometry}, \id{RvsEpochParametersSingle}, \id{VariCepheid}, \id{VariCompactCompanion} & \id{\{g,bp,rp\}\_obs\_time}, \id{obs\_time\_rv}, \id{orbit\_tp}, \id{t0\_\{g,bp,rp\}} & J2010.0 TCB & Barycentric TCB [controls] & Apply Equation~\eqref{eq:conv_j10}. Retain valid zero offsets. \\
\midrule
\id{GbotObservation} & \id{obs\tkub time\tkub jd} & J2010.0 TCB & Observatory UTC [direct] & Keep full JD (do not apply the RV zero-mask). Preserve site. For the ISO field see Table~\ref{tab:overrides_units}. \\
\midrule
\id{RvConstrainedSingleSystems}, \id{RvConstrainedMultipleSystems} & \id{t0\_rv} (singles), \id{t0\_rv\{1--4\}} (multiples) & J2010.0 TCB & Full JD [direct]; empty [schema extension] & Mask exact zeros on \id{t0\_rv} and \id{t0\_rv1}, keep other dates and site, quarantine \id{t0\_rv\{2--4\}}. Scale unverified. \\
\midrule
\id{VariMicrolensing} & \id{paczynski\{0,1,2\}\_te}, corresponding \id{\_tmax} fields, \id{paczynski2\_t0\_parallax} & Only durations have a binding & Interval [direct], J2010.0 peak [range/model], reduced JD [tie for $q$] & Keep durations. Apply Equation~\eqref{eq:conv_j10} to peaks and Equation~\eqref{eq:conv_micro} to $q$. Scale and site unverified for $q$. \\
\midrule
\id{GumSn} & \id{epoch} & J2010.0 TCB & Days from explosion [direct] & Retain signed intervals. \\
\midrule
\id{SsoObservation}, \id{CommandedScanLaw}, \id{OnboardSsoAfDetection}, \id{SsoXpEpochSpectrum} & \id{epoch}, \id{epoch\_utc} (SSO), \id{jd\_time} (scan law), \id{epoch} (Sky Mapper), \id{\{bp,rp\}\_obs\_time} (XP) & Barycentric TCB, J2010.0 & Spacecraft TCB or UTC [direct] & Add $2{,}455{,}197.5$ d. Retain UTC for \id{epoch\_utc} and TCB otherwise. Keep the spacecraft reference position. \\
\midrule
\id{SsoSource} & \id{epoch\tkub state\tkub vector}, \id{ref\_epoch\_phot} & Barycentric TCB, J2010.0 & Spacecraft and light-time-corrected TCB [range/model] & Add $2{,}455{,}197.5$ d to valid offsets. Review zero state epochs separately. Preserve the photometric light-time subtraction. \\
\midrule
\id{ApRvsEpoch}, \id{ApXpEpoch}, \id{RvsTransitDescription} & \id{observation\tkub time} (first two), \id{ccd\tkub obs\tkub times} (last) & Bound days or unbound ns & OBMT ns [known issue or direct] & All return \id{OBMT\_NS}. Pass array elements individually and retain the raw integer nanoseconds. \\
\bottomrule
\end{tabular}\par\smallskip
\begin{minipage}{0.96\textwidth}
\footnotesize
\textit{Note.} The 51 epoch rules cover 34 flagged bound fields, eight J2010.0 controls, four eclipses, three peaks, one parallax reference, and one RVS array. Tags map to JSON evidence grades: [direct] uses telemetry, sky geometry, or algebra; [tie] compares tables or external full JDs (including \id{RvCombinedOrbitalSolutions} and constrained-RV periastron ties); [range/model] pairs DM definitions with value ranges; [controls] spans J2010.0 controls graded \id{range\_and\_model} or \id{relative\_tie} in JSON; [schema extension] relies on schema consistency; [known issue] marks ESA Known Issues.
\end{minipage}
\end{table*}

\begin{table*}[t]
\centering
\caption{Unit and UCD Corrections, XML Repairs, and Field-Level Flags}
\label{tab:overrides_units}
\scriptsize
\renewcommand{\arraystretch}{0.94}
\setlength{\aboverulesep}{0.12ex}\setlength{\belowrulesep}{0.22ex}
\setlength{\tabcolsep}{1.8pt}
\begin{tabular}{@{} >{\raggedright\arraybackslash}p{3.55cm} >{\raggedright\arraybackslash}p{4.05cm} >{\raggedright\arraybackslash}p{2.15cm} >{\raggedright\arraybackslash}p{2.25cm} >{\raggedright\arraybackslash}p{4.40cm} @{}}
\toprule
Product & Field & XML & Interpretation & Action \\
\midrule
\id{NssAccelerationAstro}, its supplement, and \id{GravLensInputList} & XML descriptions & \id{<Fg>} and \id{2021A\&A} & Literal text & Escape the matching token once in the named description (Section~\ref{sec:xml}). \\
\midrule
\id{GbotObservation} & \id{obs\tkub time\tkub iso}, \id{obs\tkub time\tkub jd} & \id{?ISOTime\aq}, J2010.0 TCB & UTC at observatory & Use unitless \id{char} with \id{xtype="timestamp"} and \id{iso\_utc} (omit origin). Link the numeric JD to \id{jd\_utc} with \id{JD-origin}. \\
\midrule
\id{ApEmission} & \id{activityindex\_t2\_\{spec,\allowbreak phot,\allowbreak espcs\}\_uncertainty} and \id{t\{1,3\}} siblings & \id{mm} (t2), \id{spect.index} & \id{nm}, \id{stat.error\scb spect.index} & Relabel \id{t2} without rescaling. Add \id{stat.error;} to all nine triplet uncertainty UCDs. \\
\midrule
\id{ApEmission} & \id{massaccrrate\_espcs\{,\allowbreak \_lower,\allowbreak \_upper\}} & \id{solMass\dotb yr**-1} & \id{log(solMass\dotb yr**-1)} & Keep $\log_{10}$ values without rescaling; exponentiate only for linear $M_\odot\,\mathrm{yr}^{-1}$ rates. \\
\midrule
\id{NssMultipleOrbits} and supplement & \id{arg\_periastron2}, \id{arg\_periastron2\_error} & \id{km.s**-1} & \id{deg} & Relabel both fields. Isolate 91 candidate sentinels and flag seven other errors $\ge360^\circ$. \\
\midrule
\id{AllSourceRvs} & \id{scan\_angle\_signal\_significance}, \id{scan\_angle\_signal\_amplitude}, \id{grvs\_mag\_amplitude\_robust} & Velocity unit, position angle and Doppler UCDs & Dimensionless, km s$^{-1}$, mag & Strip the significance unit. Select the two amplitudes by name and retain their units. \\
\midrule
\id{VariAgn} & \id{linear\_trend}, \id{max\_slope} & \id{mag} & Magnitude rate & Defer conversion until the denominator is confirmed. \\
\midrule
\id{ApHot} & \id{\{av,ebminv\}\_esphs}, \id{\{rzeromag,rvmag\}\_esphs} and their uncertainties & \id{phys.magField}, \id{phys} & Four mag and four dimensionless fields & Keep the units. Use extinction, color excess, and ratio UCDs (Section~\ref{sec:units}). \\
\midrule
\id{ApXpSupp} & \id{mass\tkub gspphot\tkub \{marcs,ob,a\}} and bounds & Radius UCDs & Mass (\id{solMass}) & Use \id{phys.mass} for three central fields and \id{phys.mass;stat.value} for six bounds. \\
\midrule
\id{McmcSamplesGspPhot} & \id{logage} & \id{yr} & \id{log(yr)} & Keep logarithmic draws. For a draw $x$, the age in Gyr is $10^{x-9}$. \\
\midrule
\id{SsoObservation} & \id{phase\_angle}, \id{g\_flux} & \id{deg}; \id{phot.mag\scb stat.mean} & \id{rad} [known]; flux UCD & Relabel \id{phase\_angle} without rescaling. Keep \id{g\_flux} in \id{\aq electron\aq\dotb s**-1} and use \id{phot.flux\scb stat.mean}. \\
\midrule
\id{VariMicrolensing} & \id{paczynski\{0,1,2\}\_te\_error}; \id{paczynski2\_chi2\{,\_dof\}} & \id{stat.error\scb time.epoch}; flux UCDs & Scale errors; fit statistics & Use \id{stat.error\scb time.scale} on \id{te\_error} (in JSON). Select \id{chi2\{,\_dof\}} by name (advisory outside JSON). \\
\midrule
\id{RvConstrainedSingleSystems} & \id{t\_periastron}, \id{m2\_lower} & Numerical flags & Solution-specific anomalies & Flag $|t|>10^6$ d on \id{5300239064919282816} and negative masses on any source; keep valid siblings. \\
\bottomrule
\end{tabular}\par\smallskip
\begin{minipage}{0.96\textwidth}
\footnotesize
\textit{Note.} Look up the 21 unit/UCD rules (44 fields) via \id{get\tkub unit\tkub ucd\tkub rule()} and apply edits in client code. The helper performs four XML repairs (the three malformed \id{NEW-01} headers plus \id{GbotObservation}) and evaluates six anomaly predicates. Proposed \id{log(yr)} and \id{log(solMass.yr**-1)} follow VOUnits 1.1 \S2.9 but trigger Astropy 8.0.3 \id{W50} (Section~\ref{sec:advisories}). Validate original \id{GbotObservation} attributes first.
\end{minipage}
\end{table*}

For finite inputs in days, let $t$ be the listed input and $q,u$ the two microlensing values defined in Section~\ref{sec:timesys_other}. The applicable conversions are
\begin{align}
\mathrm{BJD}_{\mathrm{TCB}} &= 2{,}457{,}936.875\,\mathrm{d} + t
  \quad\text{(orbital, eclipse)}, \label{eq:conv_j175} \\
\mathrm{BJD}_{\mathrm{TCB}} &= 2{,}455{,}197.5\,\mathrm{d} + t
  \;\text{(bary.\ TCB)}, \label{eq:conv_j10} \\
\mathrm{JD}_{\mathrm{ref}} &= 2{,}450{,}000.0\,\mathrm{d} + q \nonumber \\
  &\approx 2{,}455{,}197.5\,\mathrm{d} + u, \label{eq:conv_micro} \\
\mathrm{JD} &= t
  \quad\text{(full JD; mask \id{0.0} on RV only)}. \label{eq:conv_jd}
\end{align}
When applying Equation~\eqref{eq:conv_j175} to orbital and eclipse epochs, propagate uncertainties before converting the barycentric Julian Date (BJD) to observatory time. Spacecraft timestamps share the JD $2{,}455{,}197.5$ origin of Equation~\eqref{eq:conv_j10} while keeping their own scale and reference position; Equations~\eqref{eq:conv_micro} and \eqref{eq:conv_jd} cover the microlensing parallax reference and full dates, and OBMT fields need a separate clock conversion. For \id{EpochAstrometryGoldenSample}, I converted each transit once via
\[
\mathrm{BJD}_{\mathrm{TCB}} = 2{,}455{,}197.5\,\mathrm{d} + \frac{\overline{t}_{\mathrm{CCD}} + t_{\mathrm{bary}}}{8.64\times10^{13}},
\]
where $\overline{t}_{\rm CCD}$ is the arithmetic mean of the AGIS-used CCD times and $t_{\rm bary}$ is \id{obs\tkub time\tkub bary\tkub corr}, both in ns.

Clients should match exact names rather than trailing wildcards, which also capture 32 uncertainty fields on periastron, RV, and compact-companion epochs, and run anomaly checks independently while keeping provenance (Appendix~\ref{app:contract}).

\needspace{6\baselineskip}
\subsection{Five Continuous Integration Checks for DPAC}
\label{sec:ci}

\begin{enumerate}
\setlength{\itemsep}{0pt}\setlength{\parskip}{0pt}
    \item \textit{Check each time reference.} Verify origin, timescale, and reference position against Table~\ref{tab:overrides_time}, separating calendar strings, absolute dates, reduced epochs, mission clocks, and intervals, with dedicated UTC references for both observatory formats.
    \item \textit{Parse diagnostic severity.} In the 13-shard live test, STILTS 3.5-6 \id{parqlint} \citep{Taylor2006} exited with status zero on all files, leaving nine clean and four with 17 nonfatal warnings. Eight warnings flagged unquoted \id{jupiterMass}, with a ninth archive-wide field on \id{Nss\allowbreak Orbital\allowbreak Alternative\allowbreak Validation\allowbreak Criteria\allowbreak K1A0\dotb m2\tkub dark} outside those shards. The \id{GaiaSource} thumbnail added six quoted \id{electron} warnings and one quoted \id{dex} warning, while the last two flagged \id{k\aq electron\aq} and a \id{String[] != String} mismatch on \id{NssTwoBodyOrbitSupp\dotb original\tkub solution\tkub types}. Because \id{parqlint} accepts \id{log(cm.s**-2)} on \id{GaiaSource} with zero warnings while flagging unquoted \id{jupiterMass}, it catches the opposite edge cases from Astropy 8.0.3 (Section~\ref{sec:advisories}). Enable \id{voparquet=true}, run both validators, fail on errors, review unexpected warnings against an allowlist even on zero exit, map all nine Jupiter-mass fields, and handle \id{log(...)} units in warning mode or client code under Astropy 8.0.3.
    \item \textit{Check scale and meaning.} Validate dimensions, transforms, and UCDs in TAP and XML, using algebraic checks like the calcium uncertainty identity when unit pairs such as mm and nm pass dimensional checks.
    \item \textit{Compare shards.} Verify XML SHA-256 hashes across shards while keeping semantic checks active even when headers match.
    \item \textit{Test numerical predictions.} Where XML and the DM both declare barycentric times for \id{SsoXpEpochSpectrum}, header and prose comparisons miss the error. Automated checks should test physical invariants directly, such as checking whether XP minus AF1 lags track the projected delay $B$ with unit slope (Section~\ref{sec:solar}), alongside orbital phase, full-JD, and posterior-age tests.
\end{enumerate}

\needspace{11\baselineskip}
\section{Conclusions}
\label{sec:summary}

Beyond ESA's Known Issues, 27 of the 142 bulk DR4 catalogs have metadata defects that affect downstream analysis. All ten orbital tables declare J2010.0 for periastron dates that velocities, AL astrometry, resolved pairs, and phase tests tie to J2017.5, whereas neighboring external RV epochs already hold full Julian Dates that either table-wide origin would corrupt.

Because one table can mix shifted offsets, full Julian Dates, spacecraft clocks, and intervals, clients must convert DR4 fields individually, keeping raw numbers and original attributes and suspending any override if a declaration changes. For exporters, the \id{SsoXpEpochSpectrum} delays show why checks against written documentation alone are insufficient without automated tests against the data.

\needspace{8\baselineskip}
\subsection{Data and Code Availability}
\label{sec:avail}

The accompanying release archive (concept DOI \href{https://doi.org/10.5281/zenodo.25403307}{10.5281/zenodo.25403307}) \citep{Baig2026} contains the 142 headers and classifications, TAP and shard evidence, plotting inputs, numerical results, versioned rules, and the Python helper. ESA distributes the \href{https://cdn.gea.esac.esa.int/Gaia/gdr4/}{bulk catalogs}.

The script \id{reproduce\_paper1\_core\_proofs.py} recomputes the RV, AL, resolved-pair, RVS--NSS, eclipse, microlensing, bin-00 XP, and RG0 log-age tests locally, writing JSON without network calls or cached fits. Placed alongside the two target catalogs, two raw epoch files, 38-pair table, and two Section~\ref{sec:solar} inputs (\id{sso\tkub xp\tkub bin00\tkub plot.parquet}, \id{mcmc\tkub logage\tkub vs\tkub apxp\tkub rg0.parquet}), it runs the offline suite automatically or with \id{-{}-offline}; \id{-{}-data-dir} and \id{-{}-microlensing} select the full NSS/RVS catalogs and frozen event table.

\noindent\begin{minipage}[b]{\columnwidth}
{\let\internallinenumbers\relax
\begin{acknowledgments}
This work has made use of data from the European Space Agency (ESA) mission \textit{Gaia}, processed by the \textit{Gaia} Data Processing and Analysis Consortium (DPAC). Funding for the DPAC has been provided by national institutions, in particular the institutions participating in the \textit{Gaia} Multilateral Agreement. This study also used the ARI Heidelberg TAP service. I thank Mark B.~Taylor for helpful feedback on VOParquet validation with STILTS and the manuscript, and the ESA \textit{Gaia} Helpdesk team for logging core metadata disclosures. Google Antigravity and OpenAI Codex assisted with scripting, verification, plotting, and editing; I reviewed all results and take full responsibility for the manuscript.
\end{acknowledgments}}

\facilities{Gaia}
\software{Astropy v8.0.3 \citep{Astropy2022}, NumPy v2.5.5 \citep{Harris2020}, SciPy v1.18.1 \citep{Virtanen2020}, PyArrow v26.0.1 (Apache Arrow), STILTS 3.5-6 \citep{Taylor2006}, Matplotlib v3.11.2 \citep{Hunter2007}}
\end{minipage}\par
\setlength{\bibsep}{0pt plus 0.2pt}

\appendix
\renewcommand{\theHtable}{\thesection.\arabic{table}}
\renewcommand{\thetable}{\thesection\arabic{table}}
\setcounter{table}{0}

\section{Per-System Benchmarks and Orbital Sensitivity Checks}
\label{app:benchmarks}

Table~\ref{tab:benchmarks} lists the individual RV and AL comparisons, and Table~\ref{tab:sensitivity} summarizes the selection criteria for the complementary sensitivity and cross-table phase tests; throughout both tables, quoted fit uncertainties are conditional on fixed orbital elements.

To document the \id{ResolvedPairOrbit} geometry used in Section~\ref{sec:orbital}, \id{resolved\tkub pair\tkub orbit\tkub 38\tkub eligible.parquet} stores the signed east and north separation vectors for the 38 eligible systems, with null entries for the four unmatched secondaries noted in the main text. Positions use secondary minus primary with right ascension differences scaled by the cosine of the mean declination, and scoring $\min_{\pm}\|\boldsymbol{x}_{\rm obs}\pm\boldsymbol{x}_{\rm model}\|$ at JD $2{,}457{,}936.875$ yields the residuals summarized in Table~\ref{tab:sensitivity}.

\begin{table*}[!ht]
\centering
\caption{Fixed-Element Comparisons for 14 RV and Three AL Systems}
\label{tab:benchmarks}
\footnotesize
\renewcommand{\arraystretch}{1.28}
\setlength{\tabcolsep}{1.5pt}
\begin{tabular*}{\textwidth}{@{\extracolsep{\fill}}llrrrrrrr@{}}
\toprule
\id{source\tkub id} & Product (Type) & $P$ (d) & $e$ & $N$ & RMS$_{\mathrm{J2010.0}}$ & RMS$_{\mathrm{J2017.5}}$ & $\chi^2_{\mathrm{J2017.5}}$ & $\Delta\chi^2$ (J2010.0$-$J2017.5) \\
\midrule
\multicolumn{9}{@{}l}{\textsc{Part A: 14-System Radial-Velocity Sample} (RMS in $\mathrm{km\,s^{-1}}$; $N = 531$ clean RVs; unrounded total $\Delta\chi^2 = +3{,}166{,}037.03$)} \\
\id{5613698010243684224} & \id{NssTwoBodyOrbit} (SB1) & 636.688 & 0.607 & 81 & 17.77 & 0.19 & 105.49 & $+957{,}350.6$ \\
\id{6425795958477665280} & \id{NssTwoBodyOrbit} (AS-SB1) & 726.230 & 0.793 & 81 & 25.78 & 0.24 & 155.94 & $+2{,}050{,}265.0$ \\
\id{2107161743410940672} & \id{NssTwoBodyOrbit} (SB1) & 20.968 & 0.553 & 38 & 55.07 & 1.73 & 49.89 & $+47{,}944.0$ \\
\id{3852994515334272768} & \id{NssTwoBodyOrbit} (AS-SB1) & 33.874 & 0.397 & 39 & 20.37 & 1.82 & 43.82 & $+5{,}074.0$ \\
\id{4374094955965067648} & \id{NssTwoBodyOrbit} (AS-SB1) & 36.917 & 0.581 & 35 & 24.61 & 3.59 & 25.75 & $+1{,}916.5$ \\
\id{2107461291609455744} & \id{RvsTwoBodyOrbit} (CU6)$^a$ & 35.777 & 0.617 & 17 & 35.08 & 17.37 & 111.55 & $+501.0$ \\
\id{2107644772611873408} & \id{RvsTwoBodyOrbit} (CU6) & 263.930 & 0.796 & 38 & 10.14 & 1.49 & 70.43 & $+3{,}044.5$ \\
\id{3848734178359438976} & \id{RvsTwoBodyOrbit} (CU6) & 119.925 & 0.393 & 30 & 12.66 & 0.92 & 142.53 & $+28{,}957.3$ \\
\id{520352128482187136} & \id{RvsTwoBodyOrbit} (CU6, $P>2739$) & 3,598.216 & 0.870 & 43 & 5.55 & 4.12 & 50.21 & $+81.0$ \\
\id{5004137766041813888} & \id{NssMultipleOrbits} (SB1SB1)$^b$ & 11.878 & 0.322 & 43 & 53.19 & 1.44 & 28.84 & $+41{,}874.5$ \\
\id{4373465352415301632} & \id{BhTwoBodyOrbit} (Gaia BH1)$^a$ & 185.425 & 0.432 & 19 & 44.98 & 15.97 & 44.97 & $+725.4$ \\
\id{4318465066420528000} & \id{BhTwoBodyOrbit} (BH3, $P>2739$) & 4,399.627 & 0.739 & 17 & 47.27 & 1.61 & 19.12 & $+19{,}613.9$ \\
\id{4374463257999709568} & \id{NssTwoBodyOrbitSupp} (AS-SB1) & 50.531 & 0.376 & 22 & 21.70 & 1.55 & 33.42 & $+5{,}459.0$ \\
\id{4374052113666984448} & \id{NssTwoBodyOrbitSupp} (AS-SB1) & 465.163 & 0.583 & 28 & 5.66 & 0.34 & 13.28 & $+3{,}230.2$ \\
\midrule
\multicolumn{9}{@{}l}{\textsc{Part B: 3-System 1D Along-Scan Astrometry Sample} (RMS in mas; 5-param.\ fit + $0.05\,$mas floor; total $\Delta\chi^2_{\mathrm{AL}} = +40{,}813.5$)} \\
\id{4373465352415301632} & \id{BhTwoBodyOrbit} (Gaia BH1) & 185.425 & 0.432 & 64 & 1.586 & 0.0357 & 18.35$^c$ & $+36{,}175.4$ ($+82{,}999.1^c$) \\
\id{410735148519212672} & \id{NssTwoBodyOrbitSupp} (Orbital) & 952.493 & 0.372 & 130 & 0.315 & 0.105 & 431.32$^c$ & $+3{,}540.7$ ($+17{,}188.1^c$) \\
\id{2662295608063872} & \id{NssTwoBodyOrbitSupp} (Orbital) & 1,785.473 & 0.738 & 73 & 0.242 & 0.092 & 181.86$^c$ & $+1{,}097.4$ ($+4{,}803.5^c$) \\
\bottomrule
\end{tabular*}\par\smallskip
\begin{minipage}{0.96\textwidth}
\footnotesize
\textit{Notes.} Displayed headline totals reflect unrounded per-star sums ($\chi^2_{\mathrm{J2017.5}} = 895.23$, $\Delta\chi^2_{\mathrm{RV}} = +3{,}166{,}037.03$, unfloored $\Delta\chi^2_{\mathrm{AL}} = +104{,}990.73$). $^a$\,Larger \id{J2017.5} RV RMS reflects large per-transit formal RVS uncertainties (medians $5.99$ and $7.38\,\mathrm{km\,s^{-1}}$) plus unclipped residual tails. $^b$\,Double-orbit \id{SB1SB1} sum; inner period and eccentricity listed. $^c$\,Parenthetical $\Delta\chi^2_{\mathrm{AL}}$ values refit the five astrometric nuisance parameters without the $0.05\,$mas floor. Unfloored $\chi^2_{\mathrm{J2017.5}}$ values are $42.04$, $1{,}964.25$, and $743.24$; reduced $\chi^2_{\mathrm{AL}}/(N-5)$ values (floored/unfloored) are $0.31/0.71$, $3.45/15.71$, and $2.67/10.93$, and the two non-BH1 stars sum to $+4{,}638.1$ floored and $+21{,}991.6$ unfloored.
\end{minipage}
\end{table*}

\clearpage
\begin{table*}[!ht]
\centering
\caption{Sensitivity to RV Selection and Cross-Table Phase Tests}
\label{tab:sensitivity}
\scriptsize
\renewcommand{\arraystretch}{1.27}
\setlength{\tabcolsep}{3.5pt}
\begin{tabular}{@{} >{\raggedright\arraybackslash}p{3.00cm} >{\raggedright\arraybackslash}p{3.05cm} r >{\raggedright\arraybackslash}p{3.40cm} >{\raggedright\arraybackslash}p{4.76cm} @{}}
\toprule
Test or product & Selection & Sample & Result & Details \\
\midrule
\multicolumn{5}{@{}l}{\textsc{Part A: Radial-Velocity Deletion and Secondary Filter Runs}} \\
Primary RV sample & Valid, finite $t$ and RV, $\sigma>0$, outlier probability null or $<0.25$ & 14 (531 RVs) & $\Delta\chi^2=3{,}166{,}037.03$ (14/14) & Refined offset $2{,}739.3602$ d. Removing all four CU6 systems increases the offset by 849 s. \\
Remove two dominant binaries & Exclude the two 81-transit systems & 12 (369 RVs) & $\Delta\chi^2=158{,}421.4$ (12/12) & Refined offset $2{,}739.3610$ d ($\chi^2=632.00$). \\
Remove CU6 as well & Exclude all four CU6 orbits from the 12 & 8 (241 RVs) & $\Delta\chi^2=125{,}837.6$ (8/8) & $\chi^2/N=1.075$ at J2017.5. \\
Alternative without CU6 & \id{outlier\_status=0}, $0<\sigma<25$, $|\mathrm{RV}|<500$ km s$^{-1}$ & 8 (352 RVs) & $\Delta\chi^2=2{,}322{,}574.79$ (8/8) & Offset $2{,}739.37505\pm0.00336$ d (scaled error; incl.\ BH3, BH4). Three systems supply $99.5\%$ of the inverse-variance weight. \\
Alternative including CU6 & Distinct 12-star set; primary RV filter with $\sigma<25$ km s$^{-1}$ & 12 (833 RVs) & $\Delta\chi^2=1{,}028{,}823.55$ (12/12) & Offset $2{,}739.2440$ d ($3.14$ h low; incl.\ BH1, BH2). The two CU6 systems have $\chi^2/N\simeq14.62$ for 89 RVs. The ten others give $2{,}739.37455$ d. \\
\midrule
\multicolumn{5}{@{}l}{\textsc{Part B: Cross-Table and PV Phase-Closure Checks}} \\
\id{RvsTwoBodyOrbit} vs.\ \id{NssTwoBodyOrbit} & NSS SB1/AS-SB1, $e_{\mathrm{NSS}}>0.3$, $P_{\mathrm{NSS}}>100\,$d, $|P_{\mathrm{RVS}}/P_{\mathrm{NSS}}-1|<0.002$ & 33,219 & $32{,}299/33{,}219$ favor a common origin & Subtract $\Delta$ from RVS and wrap on $P_{\rm NSS}$. Common-origin median $-39.18$ s. Reversing operands gives $32{,}309$ wins. \\
\id{NssMultipleOrbitsSupp} vs.\ RVS & $e_{\mathrm{Supp}}>0.3$, $|P_{\mathrm{Supp}}/P_{\mathrm{RVS}}-1|<0.002$ (wrap $P_{\mathrm{Supp}}$) & 70 (57 $>100\,$d) & $70/70$ favor common ($0.00401$ vs.\ $0.24484$) & $96/96$ at $<0.005$; $68/68$ \& $92/92$ requiring $e>0.3$ in both; shifting RVS gives $67/70$. \\
\id{NssMultipleOrbitsSupp} vs.\ NSS & $e>0.3$ in both, $|P_{\mathrm{Supp}}/P_{\mathrm{NSS}}-1|<0.001$ (wrap $P_{\mathrm{Supp}}$) & 159 pairs & $153/159$ solution pairs favor common & $103/106$ first-per-source; $102/106$ closest-period. \\
\id{Rv\allowbreak Combined\allowbreak Orbital\allowbreak Solutions} vs.\ \id{t0\tkub rv} & $\id{t0\tkub rv}>2.4\times10^6$, $e_1>0.3$, $|P_1/P_{\mathrm{rv}}-1|<0.002$ & 10 sources & $10/10$ favor J2017.5 ($0.00514$ vs.\ $0.29805$) & $15/15$ at $|P_1/P_{\mathrm{rv}}-1|<0.005$ (first passing row per source). \\
\id{NssMultipleOrbits} \id{t\_periastron2} vs.\ RVS & $e_2>0.3$, $|P_2/P_{\mathrm{RVS}}-1|<0.002$ & 19 pairs & $18/19$ favor common ($0.0141$ vs.\ $0.3682$) & Reversed: \id{6342932295441231104}; shifting RVS gives $17/19$; 43-RV \id{SB1SB1} $\Delta\chi^2=2.25$. \\
Constrained RV singles and multiples & Full RV JD $>2.4\times10^6$. Require $|t_{\rm peri}|<10^6$ d for singles. Use first orbit for multiples. & 387 / 111 & $346/387$ and $107/111$ favor J2017.5 & Median absolute phases 0.00836 and 0.00284 cycle. All solutions win for $303/341$ and $58/60$ sources. \\
\id{ResolvedPairOrbit} & $P<7{,}000$ d, $e>0.35$, both components found & 34 of 38 & $34/34$ favor J2017.5 & Median sky residuals 13.75 vs.\ 169.91 mas. \\
\bottomrule
\end{tabular}\par\smallskip
\begin{minipage}{0.96\textwidth}
\footnotesize
\textit{Note.} The first three selections are nested. The two alternative runs use separate, higher-cadence target lists sharing only two (Row~4) and one (Row~5) source with the primary sample and none with each other; the Row~4 scaled error inflates each orbit's curvature uncertainty by $\sqrt{\max[1,\chi^2_{\mathrm{best}}/(N-1)]}$ before inverse-variance weighting. The quoted RV offsets are conditional fits with the catalog elements held fixed. Phase residuals are in cycles. For external RV ties the JD remains fixed while the periastron origin changes.
\end{minipage}
\end{table*}

\clearpage
\setcounter{table}{0}
\section{Machine-Readable Rules and Client Behavior}
\label{app:contract}

The reference module \id{dr4\_client\_sanitize.py} reads \id{dr4\_metadata\_rules.json} (\id{schema\_version} \id{1.2.1}, \id{rule\_version} \id{dr4-audit-2026.12.30}). Its four sections define 51 \id{epoch\_rules}, 21 \id{unit\_ucd\_rules}, 4 \id{xml\_sanitizers} (the three \id{NEW-01} escapes plus \id{GbotObservation}), and 6 \id{field\_anomaly\_rules}. The 21 unit and UCD rules cover 44 fields, 35 with exact single UCD tokens and 9 unit-only, exposed through read-only \id{get\_unit\_ucd\_rule()} lookups so client code can apply the edits. At import, the module validates the local Draft 2020-12 schema, duplicate keys, finite numbers, conditional constraints, counts, alias collisions, and composite keys, and compiles the anomaly predicates under a restricted expression grammar. Internal position labels such as \id{TOPOCENTER\_GAIA} carry application context and must be translated to the appropriate VOTable vocabulary.

Table~\ref{tab:status_ref} distinguishes 17 active epoch statuses from one reserved code. In VOParquet mode, callers supply all five attributes from the original header (\id{unit}, \id{ref}, \id{timeorigin}, \id{timescale}, \id{refposition}), passing \id{None} wherever an attribute is absent, while \id{expected\_ucd} remains descriptive. TAP mode requires the unit and checks every additional attribute supplied, so omitting an unavailable \id{declared\_ref} on a bound column differs from passing \id{None}, which asserts an unbound field and conflicts with the rule. Similarly, omitting \id{declared\_unit} on either interface returns \id{MISSING\_PROVENANCE}, whereas passing \id{None} returns \id{HEADER\_CHANGED}.

\begin{table*}[!ht]
\centering
\caption{Return Values for Epoch Conversion, Anomaly Checks, and XML Repair}
\label{tab:status_ref}
\scriptsize
\renewcommand{\arraystretch}{1.14}
\setlength{\tabcolsep}{2.2pt}
\begin{tabular}{@{} >{\raggedright\arraybackslash}p{4.60cm} >{\raggedright\arraybackslash}p{2.33cm} >{\raggedright\arraybackslash}p{4.82cm} >{\raggedright\arraybackslash}p{5.10cm} @{}}
\toprule
Returned Status & Value / Provenance & Meaning & Required Caller Action \\
\midrule
\multicolumn{4}{@{}l}{\textsc{Epoch conversion} (\id{convert\_dr4\_day\_epoch}, 18 defined codes)} \\
\id{OK} & Float & Raw VOParquet input passed the five header checks. & Keep value and result object with \id{voparquet\_verified} provenance. \\
\id{TAP\_NO\_XML\_PROVENANCE} & Float & The unit and any supplied metadata agree. XML references are unavailable in TAP. & Preserve the \id{tap\_no\_xml\_provenance} warning. \\
\id{ALREADY\_CONVERTED} & Same float & Repeat mode adds zero days. & Pass the prior result to preserve provenance and the original shift. \\
\id{MASKED\_ZERO\_SENTINEL} & \id{None} & Exact zero on \id{t0\_rv} (single) or \id{t0\_rv1} (multiple). & Keep missing. Zeros elsewhere are preserved (review exact zeros in \id{SsoSource\dotb epoch\tkub state\tkub vector} separately; Table~\ref{tab:overrides_time}). \\
\id{OBMT\_NS} & \id{None} & \id{ApRvsEpoch}, \id{ApXpEpoch}, and individual \id{RvsTransitDescription} array elements. & Preserve original ns for mission-clock conversion. \\
\id{CANDIDATE\_OBMT\_UNCONFIRMED} & Reserved & No active rule returns this status. & Do not infer a day origin. \\
\id{QUARANTINE}, \id{NO\_ORIGIN} & \id{None} & Unverified \id{t0\_rv\{2,3,4\}} or a duration or relative phase. & Hold the former and preserve intervals for the latter. \\
\id{CLIENT\_SHIFTED\_UNSAFE}, \id{INVALID\_INPUT\_STATE}, \id{UNSUPPORTED\_INTERFACE} & \id{None} & XML already applied, unknown state, non-arithmetic repeat, or invalid interface. & Reload raw data after an external shift. Check state and interface. \\
\id{NULL\_OR\_NONFINITE}, \id{NON\_SCALAR\_INPUT} & \id{None} & Missing or nonfinite input, overflow, or unsupported value type. & Propagate nulls. Supply plain numeric scalars elementwise. \\
\id{HEADER\_CHANGED}, \id{MISSING\_PROVENANCE} & \id{None} & A supplied attribute differs, or a required attribute was omitted. & Suspend the override. Check the original header or TAP unit. \\
\id{PRIOR\_MISMATCH}, \id{INVALID\_PRIOR\_IN\_RAW\_MODE} & \id{None} & Prior result inconsistent or supplied in raw mode. & Check the saved result and input state. \\
\id{UNREVIEWED} & \id{None} & Unknown release, table, or column. & Leave untouched, including uncertainty intervals. \\
\midrule
\multicolumn{4}{@{}l}{\textsc{Field checks} (\id{flag\_field\_anomaly}) \textsc{and XML repair} (\id{sanitize\_dr4\_xml})} \\
\id{EXTREME\_EPOCH\_OUTLIER}, \id{NEGATIVE\_MASS\_LOWER\_BOUND} & String & Source and value match, or negative \id{m2\_lower}. & Flag the field in that solution. Preserve valid siblings. \\
\id{CANDIDATE\_SENTINEL\_ANGLE\_ERROR}, \id{LARGE\_ANGLE\_ERROR\_REVIEW} & String & Exact repeated angle error or other error $\ge360^\circ$. & Separate the candidate sentinel. Never wrap errors. \\
\id{MISSING\_SOURCE\_ID}, \id{UNREVIEWED}, \id{NON\_SCALAR\_INPUT}, \id{NULL\_OR\_NONFINITE}, \id{OK} & String & Absent ID for keyed test, no applicable rule, invalid input, missing value, or no predicate triggered. & Use a signed integer or ASCII decimal string ID (including negative Solar System IDs). Floats, booleans, and temporal IDs raise \id{TypeError}. \\
\id{SANITIZED}, \id{ALREADY\_SANITIZED}, \id{NO\_RULE\_FOR\_PRODUCT}, \id{GUARD\_FAILED} & \id{XmlSanitizeResult} & Repaired, already repaired, unlisted product, or unsafe patch. & Read the returned XML for the first two. Inspect failures without forcing substitutions. \\
\bottomrule
\end{tabular}
\end{table*}

\clearpage
\paragraph{Validation and worked example}
Invoking \id{dr4\tkub client\tkub sanitize.py} with \id{-{}-require-xml-cache} enforces the full header sweep, with \id{-{}-xml-cache-dir} setting an alternate cache path if needed. Across $6{,}076$ fields in 142 headers, all 51 epoch rules and 44 unit/UCD fields matched and all 32 potentially confusable error columns stayed unchanged. Test scalars yielded 41 \id{OK}, three \id{OBMT\_NS}, three \id{QUARANTINE}, four \id{NO\_ORIGIN}, and $6{,}025$ \id{UNREVIEWED}. All four repaired headers passed strict Astropy VOTable parsing; the XML guards verify product, table, context, target count, field types, and Gbot time references, protect comments and CDATA, reparse the output, and leave already repaired headers unchanged.

The example below converts HD~14787 (Table~\ref{tab:worked_example}); in production, attributes should be extracted directly from each incoming file. Because passing a bare converted float back in raw mode risks shifting it twice, callers should retain the result object and invoke repeat mode.
\vspace{3pt}
{\footnotesize
\begin{verbatim}
from dr4_client_sanitize import convert_dr4_day_epoch as epoch, flag_field_anomaly
tbl, col = "RvConstrainedSingleSystems", "t_periastron"
hdr = dict(release="gaiadr4", declared_unit="d", declared_ref="ref_JD_BARYCENTRIC",
           declared_origin="2455197.5", declared_timescale="TCB", declared_refposition="BARYCENTER")
unbound = dict(release="gaiadr4", declared_unit="d", declared_ref=None,
               declared_origin=None, declared_timescale=None, declared_refposition=None)
assert flag_field_anomaly(tbl, col, 300.191895, source_id="24570756281835392") == "OK"
a = epoch(tbl, col, 300.191895, **hdr)                            # OK, 2458237.066895
b = epoch(tbl, "t0_rv", 2455555.0, **hdr)                         # OK, 2455555.0
c = epoch(tbl, "t0_rv", 0.0, **hdr)                               # MASKED_ZERO_SENTINEL
d = epoch(tbl, "t_periastron_error_m", 37.994324, **unbound)      # UNREVIEWED, keep interval
e = epoch(tbl, col, a.value, release="gaiadr4", prior=a,
          input_state="converted_by_helper")                      # ALREADY_CONVERTED
tap = dict(release="gaiadr4", interface="tap", declared_unit="d")
f = epoch(tbl, col, 300.191895, **tap)                            # TAP_NO_XML_PROVENANCE
g = epoch(tbl, col, 300.191895, declared_ref=None, **tap)         # HEADER_CHANGED
\end{verbatim}
}
\vspace{4pt}
\noindent One complete epoch record from the distributed JSON and the corresponding decision order follow.

\vspace{6pt}
\noindent\begin{minipage}[t]{0.47\textwidth}
{\footnotesize
\begin{verbatim}
{
  "release": "gaiadr4",
  "product": "NssTwoBodyOrbitSupp",
  "tap_table": "gaiadr4.nss_two_body_orbit_supp",
  "xml_table": "nss_two_body_orbit_supp",
  "field": "t_periastron",
  "expected_unit": "d",
  "expected_ucd": "time.epoch",
  "expected_ref": "ref_JD_BARYCENTRIC",
  "expected_origin_days": 2455197.5,
  "expected_timescale": "TCB",
  "expected_refposition": "BARYCENTER",
  "semantic_kind": "point_epoch_offset",
  "action": "add_origin",
  "origin_days": 2457936.875,
  "output_unit": "d",
  "output_timescale": "TCB",
  "output_refposition": "BARYCENTER",
  "evidence_grade": "direct_anchor",
  "mask_zero": false,
  "notes": "RV (2 systems) + AL astrometry (2 systems)"
}
\end{verbatim}
}
\end{minipage}\hfill
\begin{minipage}[t]{0.49\textwidth}
\footnotesize
\textbf{Decision Order (\id{convert\tkub dr4\tkub day\tkub epoch})}
\begin{enumerate}
\setlength{\itemsep}{2.5pt}
\setlength{\parsep}{0pt}
\item Require release \id{gaiadr4}, verify the input state, reject \id{client\_applied\_xml}, and validate the interface.
\item Resolve the product or TAP alias and exact field against the 51 epoch records, stopping on any unknown key.
\item In \id{converted\_by\_helper} mode, reject non-arithmetic rules and verify any supplied prior's version, key, metadata, first-pass provenance, shifts, and status. Test exact zero on masked fields before numeric comparison (tolerance $10^{-12}$ d), preserve valid masks, and mark provenance \id{caller\_asserted} if no prior is supplied.
\item In \id{raw\_catalog} mode, reject any prior, check the unit and applicable reference attributes, and parse origins strictly.
\item Verify Arrow validity and type before unpacking, handle nulls, masks, overflow, and nonfinite inputs, and reject arrays, temporal types, and unit-bearing wrappers.
\item Route clocks, quarantined fields, and intervals without day arithmetic, masking exact zero only on the two eligible RV fields.
\item Return the input plus the assigned origin (zero for full JD), retain the TAP warning where applicable, and on verified repeats set \id{origin\_days} to zero while preserving the first shift in \id{original\_origin\_days}.
\end{enumerate}
\end{minipage}

\end{document}